# Molecular characterization of multiple sclerosis in humans using physics-driven deep-learning quantification of ultra-high-field CEST MRI

Ron Moneta[1], Alex Finkelstein[2], Shahar Zachariah-Levert[3,4], Nikita Vladimirov[2], Edna Furman-Haran[5,6], Simon Weinmüller[7], Moritz Zaiss[7,8], Noam Ben Eliezer[2,1,9], Ifat Vigiser[3,4], Keren Regev[3,4], Arnon Karni[1,3,4], Hadar Kolb[3#*], Or Perlman[2,1#*]

[1]Sagol School of Neuroscience, Tel Aviv University, Tel Aviv, Israel

[2]School of Biomedical Engineering, Tel Aviv University, Tel Aviv, Israel

[3]Neuroimmunology Unit, Division of Neurology, Tel Aviv Sourasky Medical Center, Tel Aviv, Israel

[4]Gray Faculty of Medical and Health Sciences, Tel-Aviv University

[5]Life Sciences Core Facilities, Weizmann Institute of Science, Rehovot, Israel

[6]The Azrieli National Institute for Human Brain Imaging and Research, Weizmann Institute of Science, Rehovot, Israel

[7]Institute of Neuroradiology, University Hospital Erlangen, Friedrich-Alexander-Universität Erlangen-Nürnberg (FAU), Erlangen, Germany

[8]Department of Artificial Intelligence in Biomedical Engineering, Friedrich-Alexander-Universität Erlangen-Nürnberg (FAU), Erlangen, Germany

[9]Center for Advanced Imaging Innovation and Research (CAI2R), New-York University Langone Medical Center, New York, NY, United States

#H. K. and O.P. contributed equally.

*Correspondence: hadarko@tlvmc.gov.il; orperlman@tauex.tau.ac.il

# Abstract

## Background

Multiple sclerosis (MS) damages myelin and surrounding tissue through several coexisting processes. While conventional MRI cannot detect the underlying molecular changes, chemical exchange saturation transfer (CEST) MRI can probe lesion molecular composition, particularly at 7T. However, previous CEST studies in MS employed weighted signals that do not distinguish between several molecular sources and water relaxation, thereby limiting specificity.

## Methods

Ten people with MS (70 white-matter lesions) and ten age- and sex-matched healthy volunteers were scanned at 7T with a CEST MR fingerprinting protocol. A physics-driven deep-learning model mapped the proton volume fraction and exchange rate, with voxel-wise uncertainty, of three myelin-related proton pools: semisolid macromolecules (magnetization transfer, MT), aliphatic protons (relayed nuclear Overhauser effect, rNOE) and amide. Lesions were compared with healthy and contralateral normal-appearing white matter using quantitative and conventional CEST-weighted metrics.

## Results

Lesions exhibited lower semisolid proton volume fraction and exchange rate, and lower rNOE and amide proton volume fractions than healthy and normal-appearing white matter (all $P \leq 0.0001$). Quantitative parameters deviated from healthy white matter more strongly than conventional CEST-weighted metrics (absolute Glass’s delta 3.1–9.6 versus 0.5–1.4). The proton volume fractions presented lower estimation uncertainty compared to exchange rates.

## Conclusions

We describe a physics-driven deep-learning CEST framework for quantifying molecular changes in MS at 7T. The platform offers improved molecular specificity and greater sensitivity to lesion-related changes than conventional CEST weighted metrics, and identifies the semisolid MT, rNOE, and amide proton volume fractions as candidate biomarkers of myelin-related tissue content in MS.

# Plain language summary

Multiple sclerosis is a disease in which the immune system damages myelin, the fatty, protein-rich coating of nerve fibers in the brain. Standard brain scans show where damage has occurred, but not which molecules or compounds have changed. We scanned ten people with multiple sclerosis and ten healthy volunteers with a 7 Tesla MRI scanner, using a technique sensitive to proteins and lipids. An AI model based on the physics of the scan turned the images into separate quantitative measurements of these compounds and reported an uncertainty estimate for each one. Damaged areas showed a clear loss of myelin-related lipids and proteins, and these measurements distinguish damaged from healthy tissue better than existing alternative methods. This approach could help doctors monitor myelin damage noninvasively and potentially track its repair.

# Introduction

Multiple Sclerosis (MS) is a chronic, inflammatory, autoimmune disease of the central nervous system (CNS), affecting the brain and spinal cord[1]. It is the most common disabling neurological disease in young adults[2], affecting more than 2.8 million people worldwide[3]. The disease is characterized by pathological heterogeneity, in which demyelination, inflammation, axonal degeneration, and remyelination coexist and evolve over time[4]. The extent of injury and repair differs between lesions and patients, resulting in multifocal and diffuse tissue damage of varying severity[5]. Despite significant advances, MS etiology and underlying molecular mechanisms remain incompletely understood. Disease-modifying therapies substantially reduce disease activity and, to a lesser extent, slow long-term progression, but are not curative. Capturing this heterogeneous parenchymal pathology is therefore central to monitoring MS and a prerequisite for developing repair-promoting therapies, yet it is only partially reflected in conventional structural magnetic resonance imaging (MRI)[6,7].

Conventional structural MRI is the fundamental tool for MS diagnosis and monitoring, and represents the core of all current diagnostic guidelines[8]. The technique reliably detects active and chronic white matter lesions (WML), but falls short in two main aspects in characterizing the underlying pathology. First, spatial resolution and signal-to-noise ratio (SNR) are limited at 1.5 and 3T. Second, conventional contrasts lack pathophysiological sensitivity; although they can detect damaged tissue they are very limited in identifying the associated molecular changes[7].

The lack of molecular specificity can be improved by the use of ultrahigh-field (UHF) MRI, particularly at 7T, which offers higher resolution and SNR, thereby improving lesion detection and characterization[9,10]. Additional improvement can be achieved with chemical exchange saturation transfer (CEST) MRI, a molecular MRI technique that has been increasingly examined in MS[11]. CEST indirectly detects low-concentration compounds by exploiting the chemical exchange of their protons with the abundant protons in water molecules in the tissue[12]. Selectively saturating these exchangeable protons, which continuously exchange with water, transfers the saturation to the much larger water pool and produces a measurable reduction in the water signal. This amplification enables the measurement of millimolar concentrations of compounds that would be undetectable by conventional MRI, and provides higher sensitivity than magnetic resonance spectroscopy (MRS)[13,14].

Preclinical and clinical CEST-weighted studies have been able to distinguish MS lesions from normal-appearing white matter (NAWM) and healthy white matter (WM)[15,16,17,18,19,20],suggesting the potential of a biomarker of demyelination[21]. The results of similar studies that used 7T CEST MRI in MS to significantly improve both spatial and spectral resolution have validated the earlier molecular findings[22,23]. However, traditional CEST analyses have inherent limitations, namely a relatively long scan time and contrast arising from the combined contributions of multiple solute pools and tissue properties, including the proton volume fraction and exchange rate, and water relaxation[24]. Standard CEST analyses, based on the Magnetization Transfer Ratio (MTR), MTR asymmetry ($MTR_{asym}$) or even Lorentzian fitting provide only semi-quantitative estimates and cannot isolate the exact proton exchange parameters of individual proton pools.

The increased use of $T_1/T_2$ Magnetic resonance fingerprinting (MRF)[25,26,27,28] and its extension to CEST-MRF[29,30,31,32] has opened new opportunities for rapid simultaneous quantification of multiple compounds and biophysical tissue parameters. CEST-MRF solves the inverse problem of estimating quantitative tissue parameters from the measured CEST signal, namely the solute proton volume fraction ($f_s$) and its exchange rate with water ($k_{sw}$). The specificity of this molecular information and its potential benefits have been demonstrated in several pathologies. In preclinical glioblastoma, semisolid and amide-based CEST-MRF biomarker maps of intracellular pH, protein, and lipid concentrations revealed an early, treatment-induced apoptotic response[33]. In a mouse model of Parkinson’s disease, CEST-MRF revealed disease-associated molecular changes that conventional $MTR_{asym}$ analysis missed[34]. In patients with brain metastases, distinct tumor compartments exhibited different CEST-MRF parameter values, potentially improving the specificity of tumor characterization[35].

A recent study[36] used a supervised fully connected neural network (FCNN) with 7T saturation-transfer MRF data to quantify semisolid magnetization transfer (MT) and relayed nuclear Overhauser effect (rNOE) parameters in the cuprizone mouse model of MS. Although promising, the results have several limitations. First, the cuprizone model only partially reproduces MS pathology, and remyelination occurs spontaneously once cuprizone is withdrawn. It therefore does not capture the focal, immune-mediated and often chronic lesions that characterize MS in humans[37]. Second, MRI findings in mice do not translate directly to humans. White matter anatomy, tissue relaxation and partial-volume effects differ between species, and clinical 7T scanners impose specific absorption rate (SAR) limits and greater $B_0$ / $B_1$ field inhomogeneity. The approach must therefore be validated in people with MS. Third, the amide proton pool was not quantified, although amide-sensitive CEST contrast has shown promise for detecting demyelination in preclinical[38] and clinical studies[18,19]. Finally, supervised FCNN-based MRF has inherent limitations including the requirement for a pre-simulated signal dictionary at discrete parameter values that is slow to generate and storage-intensive, followed by lengthy network training[33]. Moreover, the network returns point estimates without any measure of their uncertainty, thereby preventing assessment of per-voxel reliability. This is a substantial limitation for maps intended to inform clinical decisions.

A physics-structured variational autoencoder (PS-VAE) was recently suggested as a means of addressing these challenges[39]. It is trained directly on the acquired data in a self-supervised manner, without a pre-simulated dictionary. The model estimates the full voxel-wise posterior distribution of the tissue parameters, yielding parameter maps together with their uncertainty. PS-VAE, within a practical computation time, is faster, lighter and more transparent than supervised approaches, and has shown promising results at 3T in healthy volunteers and in patients with Alzheimer’s disease and glioblastoma[39].

Here, we extend the PS-VAE approach to quantify the semisolid MT, rNOE, and amide proton exchange parameters from data acquired at 7T in people with MS. This exploits the improved spatial and spectral resolution of ultra-high field MRI and provides uncertainty-aware maps of all three molecular targets. In addition, we investigated whether such quantitative CEST parameters can serve as biomarkers of MS pathology and deepen the molecular understanding of the disease.

## Methods

**Participants**. Participants were recruited between March 2025 and February 2026. MS was diagnosed according to the 2024 McDonald criteria[40]. Inclusion criteria were a confirmed diagnosis of MS, age ≥18 years, and the ability to provide informed consent. Exclusion criteria were any contraindication to 7T MRI and the presence of any other major neurological disorder. Ten people with MS (6 men and 4 women; age 36.1 ± 10.8 years, mean ± standard deviation) and ten age- and sex-matched healthy volunteers (6 men and 4 women; age 36.3 ± 8.6 years) were enrolled. The study was approved by the Institutional Review Board of the Tel Aviv Sourasky Medical Center (approval no. 0216-24-TLV) and was conducted in accordance with the Declaration of Helsinki. All participants gave written informed consent. All acquired datasets were included in the analysis.

**MRI acquisition**. All imaging data were acquired on a 7T MRI scanner (Magnetom Terra, Siemens Healthineers, VE12U-SP01), equipped with a 1Tx/32Rx head coil (Nova Medical, Wilmington, MA).

**CEST-MRF**. Semisolid Magnetization Transfer (MT), amide, and rNOE MRF data were acquired using a hybrid Pulseq-CEST protocol[41,42]. Each protocol used a saturation train of 31 x 100 ms rectangular pulses at 50% duty cycle. The first image was an unsaturated M0 reference, acquired after a 15 s delay. Saturation power in the MT protocol varied between 0-4 µT and the frequency offset varied over 6-14 ppm. The train was lengthened to improve saturation efficiency, particularly in lesions with long $T_1$ time. In the amide and rNOE protocols, the frequency offset was fixed at 3.5 ppm or -3.5 ppm from water, respectively[33,43]. In 4 of the 20 subjects, specific absorption rate (SAR) limits restricted acquisition to the first 24 of the 31 raw MRF images. As a previous study has demonstrated that the first 24 images retain parameter-encoding capability comparable to that of the full 31 images[39], only these first 24 image in all subjects were used for consistency. All protocols used a 3D centric-reordered gradient echo (GRE) readout covering 16 slices at 1.56 mm isotropic[44,45]. The acquisition time of each protocol was 5:25 min:s for all 31 images and 4:17 min:s for the first 24. CEST-MRF saturation parameters and scan times are presented in **Supplementary Tables 1 and 2**.

**Auxiliary maps for quantification**. $T_1$ maps were acquired using a saturation-recovery pulse sequence (18 recovery delays, 0.1-10 s) with the same field of view (FOV), geometry, and 3D readout module as the CEST-MRF scans. The acquisition time for the $T_1$ mapping was 1:47 min:s. $T_2$ maps were obtained for all but two subjects with a 2D multi-slice multi-echo spin-echo (MESE) sequence (14 echoes, TE = 10.6–148.4 ms; TR = 4000-6000 ms (increased when needed to remain within SAR limits)). Sixteen contiguous 1.6 mm axial slices were acquired (FOV 200 × 162 $mm^2$, matrix 128 × 104, in-plane resolution 1.56 × 1.56 $mm^2$, bandwidth 300 Hz/pixel, GRAPPA factor 2, one average). Acquisition time was 4:12–5:58 min:s, depending on TR. In the remaining two subjects, $T_2$ maps were derived from a $T_2$-prepared scan acquired with the same 3D readout as the CEST-MRF scans ($T_2$-preparation times 10–1000 ms; acquisition time 2:24 min:s). $B_0$ and $B_1$ were mapped using the WASABI method (water-shift and $B_1$ mapping)[46], using the same 3D readout as the CEST MRF protocols (acquisition time 3:10 min:s).

**Conventional CEST**. A conventional CEST Z-spectrum was acquired for comparison (saturation pulse power ($B_1$) = 0.57µT, 60% duty cycle, 120 Gaussian pulses of 15 ms, 56 offsets from -300 to 100 ppm; acquisition time 6:18 min:s), with the same readout as the CEST MRF protocol. Saturation definitions are available according to Pulseq-CEST standard at: https://github.com/kherz/pulseq-cest-library/tree/master/seq-library/MultiPool_7T_001_0p57uT_120Gauss_DC60_3s_brain[47].

**Structural imaging**. $T_1$-weighted MP2RAGE (TR = 6000 ms; TE = 2.08 ms; $TI_1/TI_2$ = 835/2700 ms; flip angles $4^o/5^o$; 0.65 mm isotropic; FOV 208 x 208 $mm^2$; matrix 320 x 320; 240 slices; bandwidth 240 Hz/pixel; GRAPPA factor 3; acquisition time 12:38 min:s) and a 3D sagittal $T_2$-weighted FLAIR (TR = 9000 ms; TE = 271 ms; TI = 2600 ms; echo train length 191; 0.83 × 0.83 × 0.8 $mm^3$; FOV 225 x 225 $mm^2$; matrix 272 x 272; 224 slices; bandwidth 705 Hz/pixel; with CAIPIRINHA acceleration factor 6; acquisition time 6:47 min:s) were acquired for anatomical reference and lesion segmentation. Scan times are presented in **Supplementary Table 2**.

**Image registration and segmentation**. The $T_2$, WASABI, and CEST data were motion-corrected to the water $T_1$-mapping series using Elastix[48] (Euler transform, Mattes mutual information, two-level multi-resolution pyramid), which corrects for head motion between and within series and places all quantitative maps on a common grid (1.56 mm isotropic, 16 slices). A denoised MP2RAGE uniform image (uniform denoised, UNIDEN)[49], created by the robust combination of the INV1, INV2, and UNI images, was used as the anatomical reference. Whole-brain tissue segmentation was performed with SPM[50] (unified segmentation) in the native 0.65 mm UNIDEN space, yielding voxel-wise gray-matter (GM), white-matter (WM) and cerebrospinal fluid (CSF) probability maps. Lesions were segmented with Sequence Adaptive Multimodal SEGmentation (SAMSEG)[51,52] using the UNIDEN image and FLAIR data, and confirmed by a trained neurologist (H.K.). Lesions with a diameter below 2 mm were discarded. The UNIDEN image was registered to the CEST slab with a six-parameter rigid transform initialized from the shared scanner coordinates of both acquisitions. The fixed image was a synthetic $T_1$-weighted image computed from the fitted T1 map, which lay on the slab grid and was closer in contrast to UNIDEN than the raw saturation-recovery images. Both images were kept skull-on to improve registration. Because the CEST slab voxels (1.56 mm) are larger than the 0.65 mm segmentation voxels, the probability maps were carried to the slab to preserve partial-volume information. Each map (GM/WM/CSF) was averaged over a moving window the size of a slab voxel and resampled with trilinear interpolation, so that each slab voxel retained the fraction of its volume occupied by that tissue. A final 0.5 majority threshold made the classes mutually exclusive. The same transformation matrix and moving-window averaging were applied to the lesion masks, preserving lesion labels and removing small disconnected lesion fragments. A CEST slab voxel was assigned to a lesion when the lesion covered at least half the voxel's volume. Finally, fine manual corrections were applied where needed by a trained neurologist (H.K.).

**Tissue parameter quantification**. Estimating tissue parameters from CEST-MRF signals is an inverse problem that, for each voxel, seeks the biophysical parameters whose simulated signal best matches the measured signal. Dot-product matching and supervised neural networks[41] solve this problem but require a large pre-simulated signal dictionary and return only point estimates, without a measure of reliability. We recently reported that a physics-structured variational autoencoder (PS-VAE), trained directly on the measured data in a self-supervised manner, can rapidly estimate the full voxel-wise posterior distribution of the tissue parameters without a pre-simulated dictionary[39]. Its encoder maps the signal from each voxel to the mean and covariance matrix of a Gaussian posterior over the proton volume fraction (f) and exchange rate (k). Its decoder is a fixed, differentiable Bloch-McConnell simulator that converts posterior samples back into signals for comparison with the measured data. The posterior mean (the maximum a posteriori, MAP, estimate for a Gaussian), provides the f and k maps, and the covariance provides their uncertainty, with 95% confidence intervals of $\pm 2\sigma$, where $\sigma$ is the square root of its diagonal. We used PS-VAE in subject-specific mode, training a separate network de novo on each subject's 3D CEST-MRF data and applying it to the same data, making the maps of each subject independent of the others. At inference, the network processed each voxel from its full MRF signal trajectory together with the voxel-associated water $T_1$ and $T_2$ independently, but with a single set of weights shared by all of that subject's voxels and learned from no other subject. This procedure acts as an implicit regularizer and yields smoother maps than separate per-voxel fitting[39,53]. The separately measured $B_0$ and $B_1$ values (from the WASABI scan) were taken into account by the signal simulator.

Quantification was performed in two sequential stages[39]. The semisolid pool contributes to the signal at both +3.5 and −3.5 ppm from water, but it can be estimated independently from a dedicated protocol whose saturation offsets (6–14 ppm) are free from amide and rNOE contributions. We therefore first estimated the semisolid MT parameters ($f_{ss}$, $k_{ssw}$) from this protocol and provided the resulting maps as per-voxel inputs to the second stage. We then estimated the amide and rNOE parameters ($f_s$, $k_{sw}$), each from its own protocol with a separately trained network. Previously, PS-VAE was demonstrated for semisolid MT and amide imaging only[39]. Here, we extended the second stage to rNOE quantification by defining a new pool (chemical shift, relaxation, and parameter ranges) and simulating the relevant acquisition schedule, leaving the network architecture and training procedure unchanged. The framework was implemented in JAX[54] and ran on a single NVIDIA L40S GPU. Fitting all three pools for one subject, took 41 minutes.

The semisolid pool was simulated with all three magnetization components (Mx, My, Mz), as it lowered the signal residual and adhered to recent simulation standards[55]. To fit within GPU memory, each training step used a single randomly chosen slice, sub-sampled to every second voxel in each in-plane direction. Over the entire training, this scheme effectively used all brain voxels, and all were used at inference. The tissue-parameter settings for each proton pool are presented in **Supplementary Table 3**.

$T_1$ maps were calculated by traditional mono-exponential fitting. $T_2$ maps were generated with the echo modulation curve (EMC) algorithm[56,57,58], and voxels with missing or implausibly low (< 10 ms) $T_2$ were excluded. For two participants who lacked multi-echo spin-echo data, $T_2$ was mapped with a $T_2$-preparation module (10 different echo shots) and fitted mono-exponentially. A post-hoc comparison showed that the two methods agreed on $T_2$ values in the NAWM, WM, and GM.

**Conventional CEST analysis**. The Z-spectra were first corrected voxel-wise for $B_0$ inhomogeneity using the WASABI-based map, and then smoothed in-plane with a Gaussian kernel (FWHM = 2.3 mm, i.e. 1.5 pixels). The normalized signal was defined as $Z(\Delta\omega) = S(\Delta\omega)/S_0$, where $S(\Delta\omega)$ is the signal acquired with saturation at frequency offset $\Delta\omega$ from water and $S_0$ is the reference signal (acquired at -300 ppm). The magnetization transfer ratio (MTR) and its asymmetry ($MTR_{asym}$) were defined as $MTR(\Delta\omega) = 1 - Z(\Delta\omega)$ and $MTR_{asym}(\Delta\omega) = Z(-\Delta\omega) - Z(+\Delta\omega)$. Voxel-wise maps were generated at offsets of 3.5 ppm (amide), 2.0 ppm (guanidine), −3.5 ppm (rNOE), and 7.0 ppm (semisolid MT).

**Statistics and reproducibility**. Statistical analysis was done in Python 3.12 with the SciPy[59] and statannotations[60] packages. We analyzed 70 white matter lesions (WMLs) of 10 people with MS and the white matter (WM) of 10 healthy volunteers. A contralateral normal-appearing WM (NAWM) region of interest (ROI) was generated for each lesion by mirroring the lesion mask across the mid-sagittal plane. Mirrored voxels that fell within a lesion or outside the WM were replaced with neighboring WM voxels. All final NAWM ROIs were validated by a trained neurologist (H.K.). Two comparisons were performed. First, we compared the mean lesion value of each MS participant (pooled over all of that participant's lesions) with the mean WM value of each healthy volunteer to assess how lesions deviate from healthy tissue. Welch's unpaired two-tailed t-test was used as participants are independent sampling units and group variances may differ. Second, to assess how lesions deviate from non-lesional tissue within MS, we compared each lesion with its own contralateral NAWM ROI by a paired two-tailed t-test, because both the lesion and the mirrored NAWM come from the same brain. Both comparisons were applied to the quantitative parameters (see Tissue parameter quantification) and, for reference, to the conventional MTR and $MTR_{asym}$ metrics (see Conventional CEST analysis).

Effect sizes across parameters with different units were compared by converting the mean lesion value (over all lesion voxels combined) for each participant with MS to a normative deviation score relative to the mean and standard deviation (SD) of the per-subject healthy-control WM means. Group effects were quantified with Glass's $\Delta$, where $\Delta = (\mu_{MS} - \mu_{HC})/\sigma_{HC}$, which standardizes by the healthy-control (HC) SD and equals the mean of the MS participants' normative deviation scores. Analytic 95% confidence intervals (CIs) were obtained from the delta-method variance, which combines the uncertainties of the MS lesion mean, the healthy-control WM mean, and the healthy-control WM SD itself. The normative deviation scores and the $\Delta$ with its CIs were displayed against a 95% prediction interval for a new healthy control participant (calculated to be $\pm\ 2.37\sigma_{HC}$ given $n_{HC} = 10$).

# Results

## Quantitative maps reproduce the expected white-to-gray-matter contrast in healthy volunteers.

**Fig. 1** presents representative maps of water $T_1$ and $T_2$ and of the proton volume fraction and exchange rate of the semisolid MT ($f_{ss}$, $k_{ssw}$), rNOE ($f_s$), and amide ($f_s$, $k_{sw}$) pools for three healthy volunteers. Mean WM and GM values are provided in **Supplementary Table 4**. In agreement with previous studies, WM had shorter water $T_1$ and $T_2$ and higher semisolid MT and rNOE proton volume fractions than GM[31,43,61,62,63,64,65,66,67,68]. Similarly, the amide proton volume fraction was also higher in WM, as reported by some[53] albeit not all[31,35,67] previous studies. Semisolid MT $k_{ssw}$ was also higher in WM, as in previous studies[35,67], although notably, other studies have reported the opposite[31,43,53]. Amide $k_{sw}$ was similar in both tissues.

A comparison of the healthy-volunteer values with previous reports is presented in **Supplementary Fig. 1**. The WM-to-GM ratios of the semisolid MT and rNOE proton volume fractions (about 1.8) were within the previously reported range (1.2–2.8). Similarly, WM water $T_2$ (43 ms) agreed with 7T measurements (39–47 ms), whereas GM $T_2$ was slightly longer (63 vs 46–55 ms). Water $T_1$ agreed with previous 7T reports in GM[61,63] and was longer in WM, especially compared with inversion-based estimates[61,62,69,70]. The absolute proton volume fractions of the semisolid MT pool were within the range of previous reports and close to 7T quantitative MT values[68], as were the rNOE proton volume fractions[67]. The WM amide proton volume fraction was within the range of previously reported human values (0.45% vs 0.19–0.50%).

Semisolid MT $k_{ssw}$ was within the range of the reported human values (about 6–68 $s^{-1}$), and amide $k_{sw}$ lay within the wide range obtained by previous methods (about 30–370 $s^{-1}$). The rNOE $k_{sw}$ was essentially constant in both tissues (19.5–19.9 $s^{-1}$, **Supplementary Table 4**). It is therefore not shown in the figures and was not analyzed further. Notably, rNOE $k_{sw}$ is not expected to be pH-sensitive[71,72,73] or to contribute to the characterization of MS.

## Proton-exchange and relaxometry maps reveal lesion-related changes in subjects with MS

**Fig. 2** presents representative maps of water $T_1$ and $T_2$ and of the proton volume fraction and exchange rate of the semisolid MT ($f_{ss}$, $k_{ssw}$), rNOE ($f_s$) and amide ($f_s$, $k_{sw}$) pools for three subjects with MS. Lesions were clearly visible in all parameter maps, with the exception of amide $k_{sw}$. In general, WMLs exhibited higher water $T_1$ and $T_2$ and lower semisolid MT $f_{ss}$ and $k_{ssw}$, rNOE $f_s$, and amide $f_s$ than the surrounding WM.

At the group level, the values in the WML differed significantly from those in both healthy-control WM (**Fig. 3a**) and MS patient NAWM (**Fig. 3b**) for six of the seven parameters (all but amide $k_{sw}$; $P < 0.0001$). Values below are given as WML vs healthy WM (per-subject mean ± SD) followed by WML vs NAWM (per-lesion and matching NAWM mean ± SD): Water $T_1$ (2007 ± 95 vs 1564 ± 56; 2003 ± 257 vs 1557 ± 165 ms) and $T_2$ (66.4 ± 9.0 vs 42.9 ± 5.8; 70.3 ± 29.8 vs 47.0 ± 9.9 ms) were higher in WML samples, which is consistent with the demyelination and axonal loss typical of chronic MS lesions[74,75,76]. Similarly, the lower semisolid MT $f_{ss}$ values (9.68 ± 1.05 vs 15.62 ± 0.62; 9.77 ± 3.06 vs 15.45 ± 3.21 %) are consistent with the expected loss of myelin-associated lipids and semisolid macromolecules[77,78]. Semisolid MT $k_{ssw}$ was also lower (13.98 ± 1.37 vs 17.96 ± 1.29; 13.76 ± 2.66 vs 17.24 ± 2.37 $s^{-1}$), which may reflect the change in tissue composition[33]. The lower rNOE $f_s$ (1.26 ± 0.16 vs 2.00 ± 0.10; 1.24 ± 0.38 vs 1.95 ± 0.42 %) is consistent with loss or alteration of mobile myelin-associated lipids[79,80]. The lower amide $f_s$ (0.31 ± 0.04 vs 0.45 ± 0.04; 0.29 ± 0.09 vs 0.41 ± 0.1 %) may reflect axonal loss and a reduced mobile protein and peptide content[81]. Although amide $k_{sw}$ is base-catalyzed and depends on intracellular pH[82], it did not differ significantly in either group-level comparison (130.8 ± 45.1 vs 108.8 ± 8.0; 109.8 ± 58.1 vs 98.0 ± 39.2 $s^{-1}$; $P = 0.16$ vs healthy WM, $P = 0.08$ vs NAWM). It’s between-subject SD in WMLs however, was sixfold higher than that in healthy WM. Possible explanations are considered in the Discussion section.

Because the lesion-level tests treat lesions rather than subjects as the unit of analysis, we repeated the comparison on per-subject means (**Supplementary Fig. 2**). All parameters except amide $k_{sw}$ differed between lesions and NAWM (paired t-test, $n = 10$, $P \leq 0.002$) and between lesions and healthy WM (Welch’s t-test, $P \leq 0.0001$). NAWM did not differ from healthy WM for any parameter (Welch’s t-test, $P$ = 0.08–0.97).

To further characterize the lesion-level and per-subject variability we computed, for each quantitative MRI parameter, the percentage difference between each lesion and its matched NAWM ROI and presented these differences per subject (**Supplementary Fig. 3**). For water $T_1$, $f_{ss}$, $k_{ssw}$, rNOE $f_s$ and amide $f_s$, the median lesion-to-NAWM difference had the same sign in all ten subjects (sign test $P = 0.002$), supporting the group results. Similarly, the difference in water $T_2$ had the same sign in nine of ten subjects ($P = 0.021$), with one subject (S7) displaying an opposite trend, while the differences for amide $k_{sw}$ had the same sign for seven of the ten subjects ($P = 0.34$), with three subjects (S7, S8, and S10) differing in the opposite direction. Within a subject, some lesions were above and others below their NAWM values, which may reflect different lesion types.

**Uncertainty estimation.** A distinctive feature of the PS-VAE approach is that it estimates the full posterior distribution of the tissue parameters in each voxel, so every parameter estimate comes with its own uncertainty and confidence interval. For all subjects, the reconstructed signals matched the acquired data with a normalized root mean square error (NRMSE) of 3.4 ± 0.7% for MT, 3.5 ± 0.7% for amide and 6.0 ± 0.6% for rNOE (mean ± SD across subjects, similar values for healthy and MS subjects). **Fig. 4a** presents the whole-brain MAP maps together with the maps at the lower and upper bounds of the univariate confidence interval (±2 SD); additional examples are shown in **Supplementary Figs. 4–5.** For the semisolid MT and amide pools, the proton volume fractions varied less across the CI bounds than the exchange rates. In addition, the confidence intervals and confidence regions were narrower **(Fig. 4a,b).** The 95% confidence regions of the selected lesion and WM voxels did not overlap for any of the three pools, so the two tissues remained distinguishable when the full estimation uncertainty was taken into account (**Fig. 4b**). In the univariate marginals (**projections on each of the axes at Fig. 4b**), the proton volume fractions separated lesion from WM completely, whereas the exchange rates overlapped partially. The largest overlap was seen for rNOE $k_{sw}$.

**Comparison with conventional CEST-weighted imaging and metrics**. The quantitative parameters were compared to standard CEST-weighted readouts by calculating the MTR at 7 ppm (semisolid MT), $MTR_{asym}$ at 3.5 ppm (combined amide and rNOE contributions), and $MTR_{asym}$ at 2 ppm (guanidine/creatine-weighted) from a separately acquired Z-spectrum (see Methods). The results revealed a higher $MTR_{asym}$ at 3.5 ppm (Welch's t-test, $P \leq 0.01$; $n = 10$ per group) and at 2 ppm ($P \leq 0.05$) in WMLs than healthy controls, with no difference in MTR at 7 ppm ($P > 0.05$) (**Fig. 5a**). Compared with their contralateral NAWM, WMLs had a lower MTR at 7 ppm (paired t-test, $P \leq 0.01$; $n = 70$ lesion–NAWM pairs) and a higher $MTR_{asym}$ at 3.5 ppm ($P \leq 0.0001$) and at 2 ppm ($P \leq 0.0001$) (**Fig. 5b**). These changes agree with the results of previous CEST-weighted studies in MS[23] and with the quantitative results, but the conventional metrics cannot attribute them to specific sources. In addition, semisolid MT $f_{ss}$ separated WMLs from both NAWM and healthy-control WM, while MTR at 7 ppm, which is its conventional CEST analog, differentiated WMLs from NAWM but not from healthy-control WM (**Figs. 3a,b and 5a,b**).

**Quantitative CEST metrics provide larger effect sizes than conventional CEST**. To compare the quantitative and conventional metrics on a common, unit-free scale, we expressed the deviation of WMLs from healthy-control WM as an effect size (Glass's $\Delta$). Each metric was standardized by its own between-subject variability in healthy-control WM (**Fig. 6**). Semisolid MT $f_{ss}$ yielded the largest effect size ($\Delta = -9.56$, 95% CI $-14.14$ to $-4.98$), followed by water $T_1$ ($\Delta = +7.90$, 95% CI 4.06 to 11.75) and rNOE $f_s$ ($\Delta = -7.29$, 95% CI $-10.84$ to $-3.73$). Following came water $T_2$ (+4.08), amide $f_s$ (−3.81), and semisolid MT $k_{ssw}$ (−3.08), all with CIs excluding zero. Amide $k_{sw}$ had a positive effect size ($\Delta = +2.76$), but its confidence interval included zero (−1.02 to 6.54), and its direction was inconsistent across subjects: four of the ten subjects had values below the healthy mean, while one subject (+14.2) drove much of the positive $\Delta$. The effect sizes of the conventional metrics were generally smaller: $MTR_{asym}$ at 2 ppm (+1.41), $MTR_{asym}$ at 3.5 ppm (+1.39), and MTR at 7 ppm (−0.54, CI including zero). All the values are presented in **Supplementary Table 5**.

We also compared the effect sizes with the 95% prediction interval for a healthy-control volunteer outside the reference group (±2.37 SD; shaded band in **Fig. 6**). The group effect sizes of all quantitative metrics lay outside this band, with amide $k_{sw}$ only marginally (+2.76) and with a CI that included zero. This was also seen for most of the individual subjects, with a few exceptions where the values lay within the band: three subjects for semisolid MT $k_{ssw}$, one each for amide $f_s$ and water $T_2$, and four for amide $k_{sw}$. This matches the lower certainty of the exchange rates (see Uncertainty estimation) and the amide-related limitations discussed below. In contrast, the group effect sizes of the conventional metrics lay within the band, as did all individual subjects for MTR at 7 ppm and most subjects for $MTR_{asym}$ (9 of 10 at 3.5 ppm, 7 of 10 at 2 ppm), so these metrics could not reliably separate WMLs from the range expected in healthy WM. These results suggest that the quantitative metrics may be more sensitive to lesion-related changes than the conventional metrics in this cohort. However, the sample was small, and the confidence intervals were wide. The effect sizes also depend on how variable each metric is in healthy-control WM, and this variability may differ between model-based estimates and directly computed metrics. We therefore surmise that a larger cohort will be needed to confirm this ranking.

## Discussion

In this study, a self-supervised, physics-structured deep-learning model (PS-VAE) quantified the proton volume fraction and exchange rate of three proton pools (semisolid MT, rNOE, and amide), with voxel-wise uncertainty, in ten people with MS and ten matched healthy volunteers at 7T. Relative to healthy-control WM, WMLs had a 38% lower semisolid MT $f_{ss}$, a 37% lower rNOE $f_s$, a 32% lower amide $f_s$ and a 22% lower semisolid MT $k_{ssw}$, as well as a 28% longer water $T_1$ and a 55% longer $T_2$. Similar differences were found relative to the contralateral NAWM, at both the lesion and the subject level. Amide $k_{sw}$ was the only parameter that did not differ ($P = 0.16$). The proton volume fractions of the semisolid MT and rNOE pools had the largest effect sizes of the exchange parameters (Glass's $\Delta = -9.56$ and $-7.29$), whereas the conventional MTR and $MTR_{asym}$ metrics computed in the same subjects had effect sizes between $-0.54$ and $+1.41$.

The parallel reductions in $f_{ss}$ and rNOE $f_s$ are consistent with myelin loss. The semisolid pool mainly reflects myelin lipids and membrane-bound macromolecules, and MTR and quantitative MT correlate with histological myelin content in MS tissue[77,78]. The rNOE signal at −3.5 ppm arises mainly from mobile aliphatic protons of lipids and proteins[72], and lower rNOE-weighted signal has been reported in MS lesions at 3T and 7T[79,80]. Notably, a previous quasi-steady-state CEST study at 3T reported a similar pattern, with rNOE and MT contrast decreasing progressively from healthy WM to NAWM to lesions and amide contrast decreasing markedly only in lesions[81]. The lower amide $f_s$ found here may similarly reflect a loss of mobile proteins and peptides together with axonal loss[17,81]. Amide $f_s$ decreased less than $f_{ss}$ and rNOE $f_s$ with a smaller effect size ($\Delta = -3.81$). The 28% prolongation of $T_1$ agrees with previous 7T reports[83], and $T_1$ prolongation in chronic lesions has been shown histologically to scale with demyelination rather than with axonal loss[76]. The larger relative increase in $T_2$ reflects a non-specific rise in tissue water, produced by several pathological processes including demyelination, axonal loss, and gliosis[75,84]. However, neither relaxation time resolves the specific molecular changes captured by the CEST parameters. The lower $k_{ssw}$ is harder to interpret. It may reflect a change in the composition of the remaining macromolecules[33], but was estimated with lower certainty than the volume fraction (**Fig. 4**), and thus needs further investigation and confirmation.

Amide $k_{sw}$ is base-catalyzed and therefore depends on intracellular pH[82]. At the group level, its values were 20% higher in WML than in healthy WM, but the difference was not statistically significant. However, it’s between-subject SD in WMLs, was more than five times that in healthy WM, and the median lesion-to-NAWM difference was positive in seven and negative in three of the ten subjects (sign test $P = 0.34$; **Supplementary Fig. 3**). We suggest two main factors that can contribute to this heterogeneity. First, Amide $k_{sw}$ was the least certain estimated parameter (**Fig. 4**). Similarly, in the original PS-VAE study, a higher amide $k_{sw}$ in mouse tumors could not be separated from that of the contralateral tissue once the overlap of the posteriors was considered[39]. Second, reported pH changes in MS are inconsistent. $^{31}P$ MRS revealed an alkaline intracellular pH in an acute plaque (7.25 vs $7.03 \pm 0.02$ in seven controls) that normalized as the lesion resolved[85], and no pH abnormality in NAWM[85] or in a cohort of 39 people with MS[86]. In contrast, tissue acidosis was reported in inflamed spinal cord in an experimental autoimmune encephalitis animal model of MS[87], and the acid-sensing ion channel ASIC1 is upregulated in active MS lesions[88]. The direction of the pH change may therefore depend on lesion stage and inflammatory activity, which could account for the heterogeneous amide $k_{sw}$ response. A larger cohort with labeled lesions is needed before amide $k_{sw}$ can be interpreted as a pH marker in MS.

The conventional metrics reproduced the direction of previously reported changes but not their molecular origin. $MTR_{asym}$ at 3.5 ppm was higher in WMLs than in healthy-control WM and NAWM (**Fig. 5**). A similar increase was reported in cuprizone-treated rats imaged at 7T, where the APT-weighted signal ($MTR_{asym}$ at 3.5 ppm) of the demyelinated corpus callosum rose with demyelination and decreased after remyelination without returning to baseline[38]. This increase was proposed as an early marker of demyelination[21] and attributed to amide proton content[38]; an interpretation that fits the active demyelination and remyelination of the cuprizone model. In chronic MS lesions, we found that both the amide and the rNOE proton volume fractions decreased, with a larger decrease in the rNOE pool (37% vs 32%). Because $MTR_{asym}(3.5\ \text{ppm}) = Z(-3.5\ \text{ppm}) - Z(+3.5\ \text{ppm})$, a larger loss of rNOE than of amide signal raises the asymmetry even when amide content falls, and the longer $T_1$ of WMLs amplifies both effects. The $MTR_{asym}$ increase at 3.5 ppm therefore tracks lesion pathology, without identifying its source. CEST-MRF resolved these contributions in chronic MS lesions, attributing $MTR_{asym}$ increase to rNOE decrease and prolonged $T_1$ rather than to amide gain. Similarly, MTR at 7 ppm separated WMLs from NAWM but not from healthy-control WM, whereas the quantitative semisolid fraction ($f_{ss}$), separated WMLs from both. The better separation is reinforced by the low between-subject variability of $f_{ss}$ in healthy-control WM (coefficient of variation 4.0%). A tightly defined quantitative range in healthy-control tissue improves the detection of MS-related pathology. The main advantage of the quantitative approach is its specificity; it isolated the amide, rNOE and water relaxation contributions that conventional metrics combine, and distinguished changes in proton volume fraction from changes in exchange rate.

The voxel-wise posteriors provided by the PS-VAE add a measure of reliability that dictionary matching and point-estimate supervised networks lack[39]. Such a measure is needed because a close fit to the signal does not by itself guarantee that every parameter is well determined. The network was fitted self-supervised to each subject's own signals, and across subjects, the reconstructed signals matched the measured data closely with residuals of 3.4 ± 0.7% for MT, 3.5 ± 0.7% for amide and 6.0 ± 0.6% for rNOE. These are comparable to the 2.4–3.2% for the MT and amide reported for the PS-VAE at 3T in healthy volunteers and in subjects with glioblastoma or Alzheimer's disease[39]. The residual was largest for rNOE, which is the pool modeled here for the first time and whose signal at -3.5 ppm overlaps that of the semisolid. The posteriors, however, revealed that the parameters were not equally well determined. As in that study, the proton volume fractions were estimated with narrower confidence intervals than the exchange rates, and lesion and WM voxels separated mainly along the volume-fraction axis (**Fig. 4; Supplementary Figs. 4 and 5**). Similar ordering was seen in the group effect sizes, which were largest for the volume fractions and smallest for the exchange rates. Amide $k_{sw}$ was the least reliable, with a confidence interval including zero. The uncertainty maps can therefore indicate, for an individual lesion, which parameters are reliable enough to interpret. Compared with the original 3T implementation, the present work extends the PS-VAE to 7T, to the rNOE pool, and to MS. Fitting all three pools took 41 min per subject on a single GPU, without a pre-simulated dictionary.

These findings agree with those obtained with saturation-transfer MRF in the cuprizone mouse model at 7T, in which the semisolid MT and rNOE proton volume fractions of the corpus callosum decreased significantly by week 4, before changes in water relaxation were detected[36]. In MS lesions, the same two parameters decreased by 37–38% and were among the quantitative metrics with the largest effect sizes. The in vivo MS patient setting differs from the mouse model in several respects. MS lesions are focal, immune-mediated, and pathophysiologically heterogeneous, differing in age and tissue integrity, whereas cuprizone causes diffuse, toxic demyelination. Remyelination occurs in both cases but is often incomplete and more and in MS lesions than in the cuprizone model. Clinical 7T scanners also impose SAR limits on long saturation trains and have greater $B_0$ and $B_1$ inhomogeneity. The present study additionally quantified the amide pool and replaced the supervised, dictionary-trained network with self-supervised, uncertainty-aware estimation. Despite these differences, the similar loss of semisolid MT and rNOE proton volume fractions supports their interpretation as markers of myelin content.

The lesion-level analysis revealed both consistency and heterogeneity. The direction of the lesion-to-NAWM difference was largely preserved across subjects, yet individual lesions within a subject deviated by different amounts and occasionally in opposing directions. At 7T, $T_1$ alone can separate chronic lesions into demyelinated, remyelinated, and mixed types, as confirmed histologically[76] and a mixture of such lesion types may contribute to the variation observed here. The subject-level analysis provided similar results (**Supplementary Fig. 2**), and NAWM did not differ from healthy WM in any parameter, consistent with its use as an internal reference. This contrasts with previous report of an 11% lower rNOE (contrast-weighted) signal in NAWM at 7T in 15 people with MS[80]. This discrepancy may reflect our smaller sample, our NAWM definition (mirrored lesion regions and sizes rather than whole-brain NAWM), and the different metrics (Lorentzian amplitude vs proton volume fraction).

Ultra-high field offered several advantages for this application. The frequency separation between the amide, rNOE, and water resonances scales with $B_0$, reducing overlap between pools and with direct water saturation[22]. The longer $T_1$ at 7T prolongs saturation label and increases the saturation-transfer effect[12]. The higher SNR allowed 1.56-mm isotropic resolution over 16 slices, which improves the depiction and reduces partial-volume averaging in small lesions[9,10]. Using 24 of the 31 images preserved all group differences (**Supplementary Fig. 6**). The total CEST-MRF acquisition, which is about 13 min for the three protocols at 24 images, could therefore be reduced further by optimizing the number of images and the saturation length[32].

This study has several limitations. First, the cohort was small (10 subjects per group and 70 lesions), the lesions were not classified by type or activity, and no histological or longitudinal validation was available. Second, the two-stage quantification estimates the semisolid MT parameters first and passes them to the amide and rNOE stage, so errors in $f_{ss}$ and $k_{ssw}$ may propagate. The estimates also depend on the assumed tissue model and parameter ranges (**Supplementary Table 3**). In addition, the proton volume fraction and exchange rate are partly correlated in the saturation-transfer signal, so a bias in one can be compensated by the other. Third, the posterior uncertainty reflects measurement noise under the assumed signal model, but not errors in the model itself. Fourth, WM water $T_1$ (1564 ms) was measured by saturation recovery and was longer than inversion-based estimates at 7T, which are shortened by magnetization transfer (**Supplementary Fig. 1**); because $T_1$ is an input to the CEST fit, its absolute value affects the derived parameters. Fifth, the statistical comparisons were not adjusted for multiple testing, although the reported differences survive Bonferroni correction for the seven quantitative parameters ($P < 0.0001$). Finally, 7T systems are not widely available, and the CEST-MRF acquisition still takes about 13 min for 24 images. Future work should include larger, longitudinal cohorts with lesion classification and histological correlation, comparison with established myelin imaging such as myelin water imaging and quantitative MT, shorter and jointly optimized acquisition schedules, and translation to 3T, where wider availability may offset the lower spectral resolution.

In conclusion, self-supervised, uncertainty-aware CEST-MRF at 7T quantified the semisolid MT, rNOE, and amide proton pools in people with MS in about 13 min of saturation-transfer acquisition. In white-matter lesions, the semisolid MT and rNOE proton volume fractions were reduced, indicating loss of myelin-related macromolecules, and quantification attributed the lesions changes to individual proton pools that conventional CEST-weighted metrics cannot separate. The quantitative parameters separated lesions from healthy WM more clearly than conventional CEST-weighted metrics in our cohort, while the voxel-wise uncertainty identified the exchange rates, and amide $k_{sw}$ in particular, as less reliable. These results support quantitative CEST-MRF as a candidate method for characterizing myelin-related molecular changes in MS lesions (to be validated in the future in larger, longitudinal studies).

## Data availability

De-identified imaging data are available from the corresponding authors upon reasonable request, subject to approval by the Institutional Review Board of the Tel Aviv Sourasky Medical Center.

## Code availability

The PS-VAE code is available at https://github.com/momentum-laboratory/ps-vae[39].

## Acknowledgments

This work was supported by the German Research Foundation (DFG, grant No. 559955894) and Alrov Center for Digital Medicine. This project was funded by the European Union (ERC, BabyMagnet, project no. 101115639). Views and opinions expressed are, however, those of the authors only and do not necessarily reflect those of the European Union or the European Research Council. Neither the European Union nor the granting authority can be held responsible for them. Dr. E. Furman-Haran holds the Calin and Elaine Rovinescu Research Fellow Chair for Brain Research. We thank the Weizmann Institute's MRI technician team (E. Tegareh, and N. Oshri) for assistance with the human imaging scans.

## Disclosure of artificial intelligence (AI) assisted technologies

Claude Code (Anthropic) was used for occasional code-writing and text structure, organization, and refinement. The authors reviewed, edited, and validated all content and take full responsibility for the final code and text.

## Author contributions

Conceptualization: R.M., H.K., and O.P., deep learning methodology: R.M., A.F., and O.P., MRI protocol engineering: N.V., S.W., M.Z., and O.P., MRI data acquisition and/or subject recruitment: E.F.H., H.K., I.V., K.R., A.K., and O.P., clinical and lesion conformation: H.K, image pre- and/or post-processing: S.Z., N.B.E., and R.M, data analysis: R.M. and O.P., manuscript drafting: R.M., manuscript reviewing and editing: all authors, supervision: H.K. and O.P.

## Competing interests

The authors declare no competing interests.

## Supplementary Information

Supplementary Information Figures 1–6 and Supplementary Information Tables 1-5 are provided as a separate file.

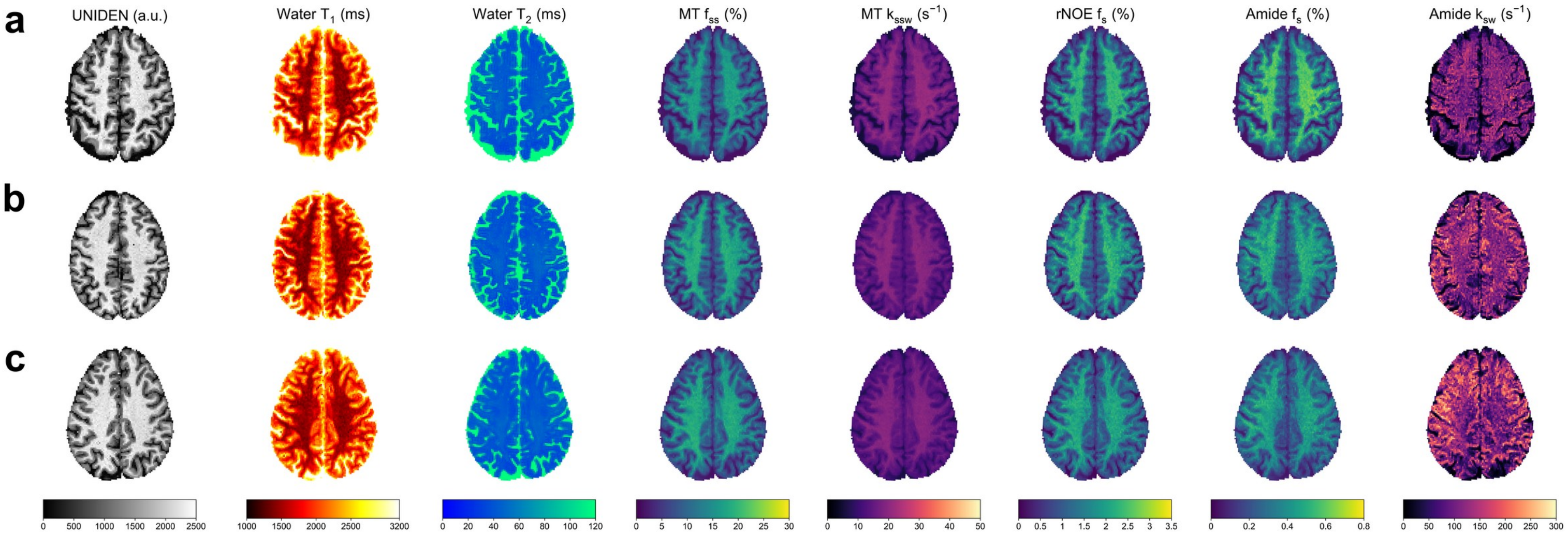

**Fig. 1. Quantitative parameter maps in healthy volunteers.** Representative axial slices from three healthy volunteers (**a-c**). From left to right: the background-denoised MP2RAGE uniform image (UNIDEN) for anatomical reference, followed by maps of water $T_1$ and $T_2$, semisolid MT proton volume fraction ($f_{ss}$) and exchange rate ($k_{ssw}$), rNOE proton volume fraction ($f_s$), and amide proton volume fraction ($f_s$) and exchange rate ($k_{sw}$), estimated with PS-VAE.

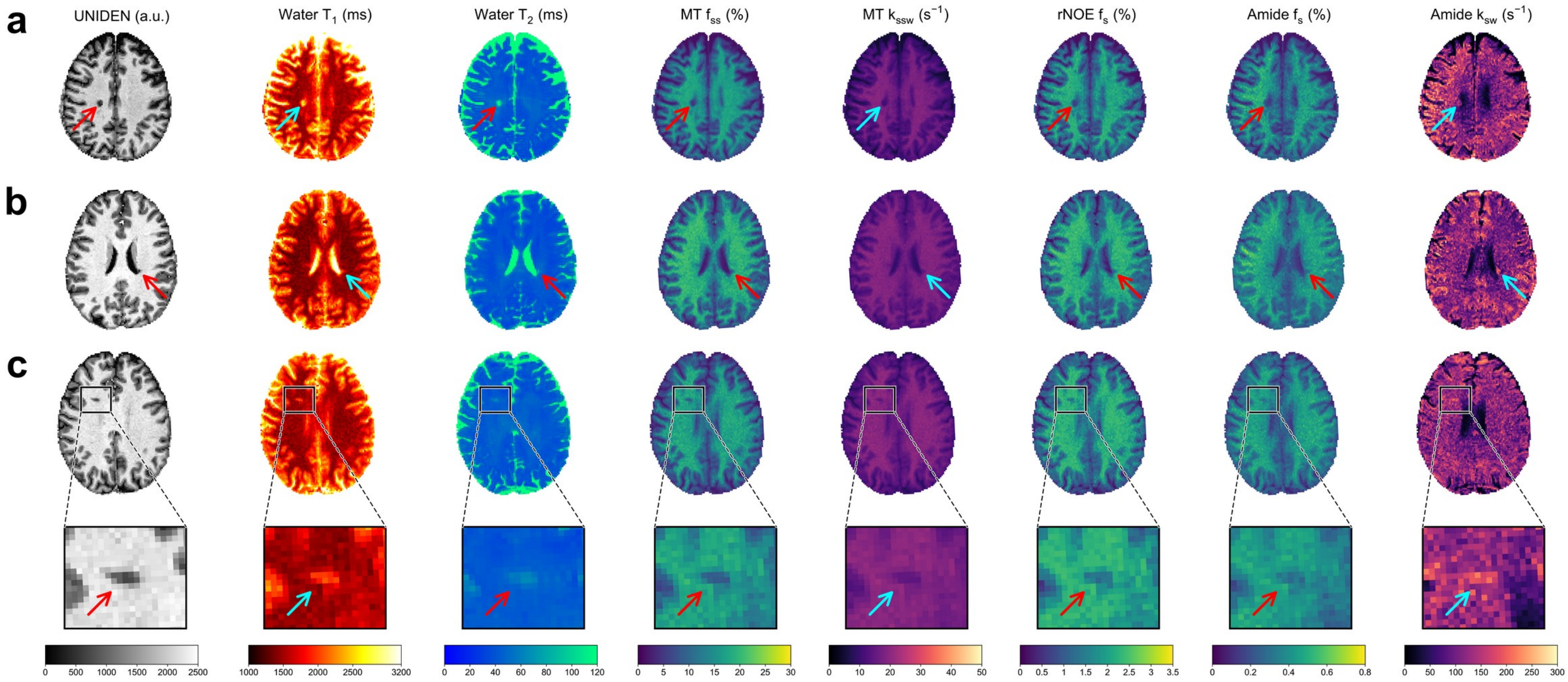

**Fig. 2. Quantitative parameter maps in subjects with multiple sclerosis.** Representative axial slices from three subjects with MS (**a-c**). From left to right: the background-denoised MP2RAGE uniform image (UNIDEN) for anatomical reference, followed by maps of water $T_1$ and $T_2$, semisolid MT proton volume fraction ($f_{ss}$) and exchange rate ($k_{ssw}$), rNOE proton volume fraction ($f_s$), and amide proton volume fraction ($f_s$) and exchange rate ($k_{sw}$), estimated with PS-VAE. Arrows indicate white matter lesions (red or cyan, chosen for visibility against each color map). In **c**, the boxed lesion region is enlarged below each map.

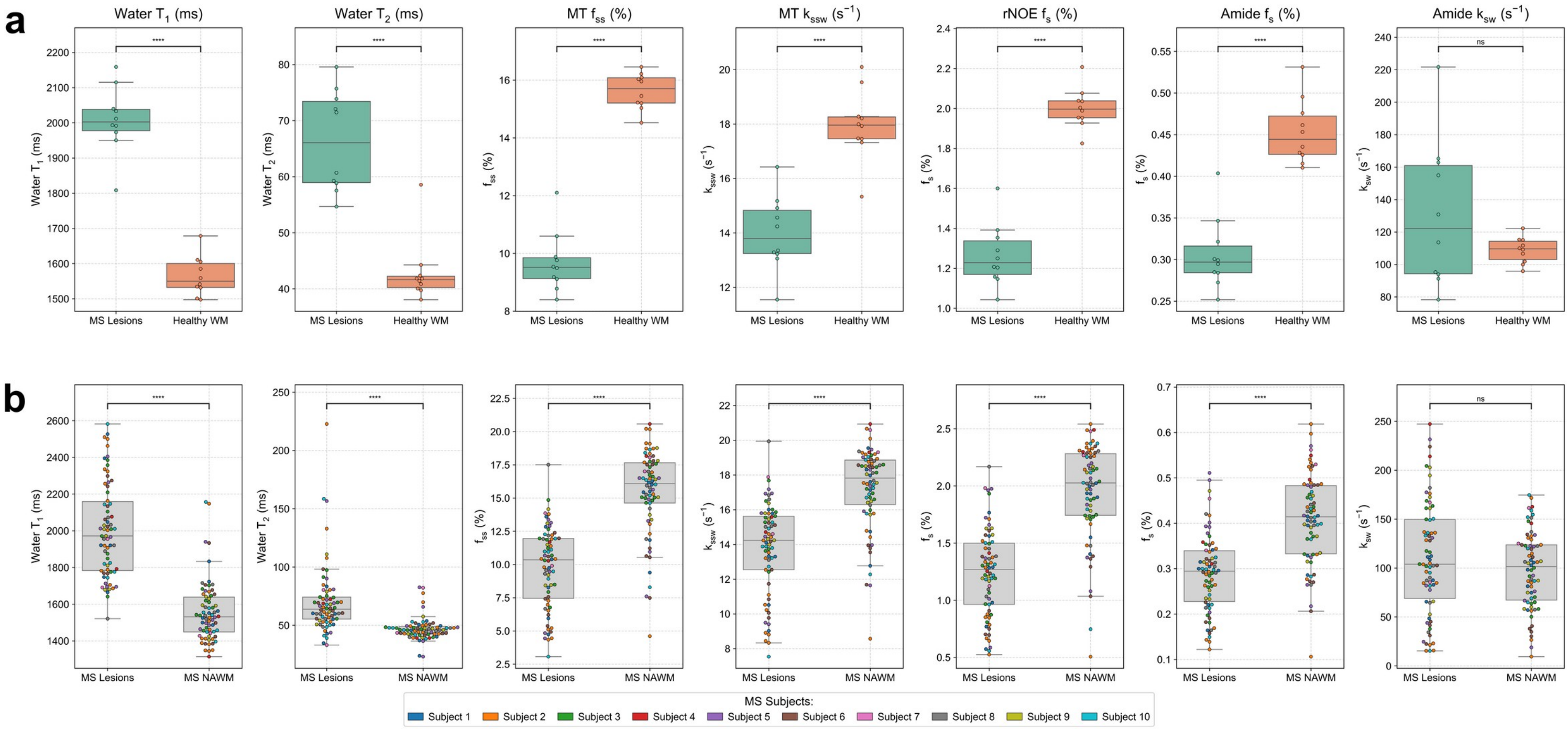

**Fig. 3: Quantitative group comparison.** Statistical analysis (two-tailed t-test) of the quantitative parameter values obtained at the lesion ROI compared to those obtained at the WM of healthy volunteers (**a**), or to the NAWM ROI of the same subjects with MS (**b**). Each point represents a per subject mean of its lesion ROIs (n=10, **a**), Healthy WM ROI (n=10, **a**), a single lesion ROI (n=70, **b**) or it’s matching NAWM ROI (n=70, **b**). ****$p<0.0001$. ns = non significant.

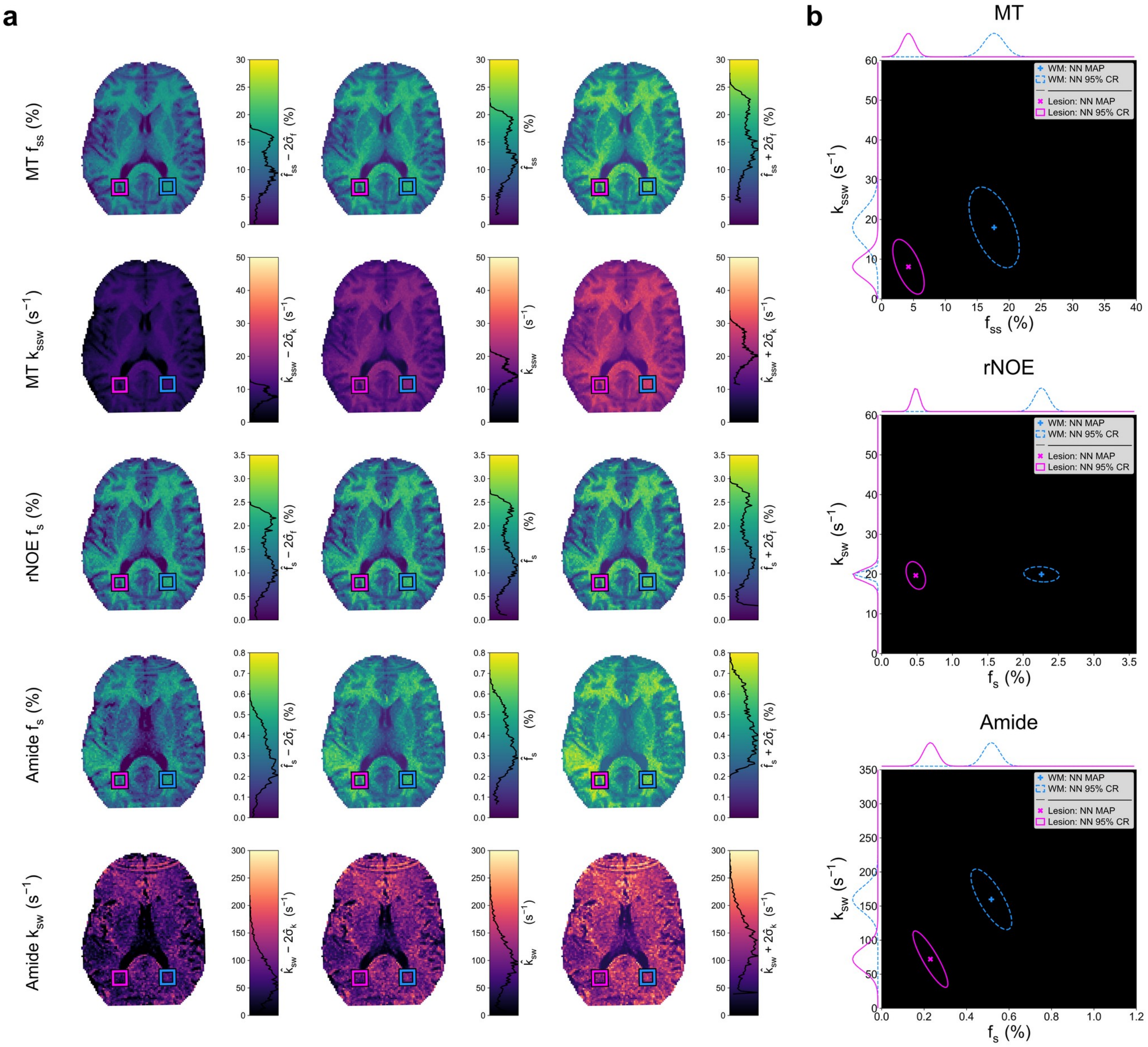

**Fig. 4. Uncertainty-aware quantification of the semisolid MT, rNOE and amide tissue parameters in a representative subject with MS. a.** PS-VAE output maps of the maximum-a-posteriori (MAP) estimates (center column), alongside the lower (MAP − $2\hat{\sigma}$, left) and upper (MAP + $2\hat{\sigma}$, right) bounds of the univariate confidence interval (**CI**). Rows show the semisolid MT proton volume fraction ($f_{ss}$) and exchange rate ($k_{ssw}$), the rNOE proton volume fraction ($f_s$), and the amide proton volume fraction ($f_s$) and exchange rate ($k_{sw}$). The distribution of each map across the slice is displayed inside its colorbar. Boxes mark randomly chosen pixels in a lesion (magenta) and in WM (blue). **b**, Multi-parametric confidence regions (CRs) for the marked lesion and WM pixels, shown for each proton pool in the proton volume fraction-exchange rate plane. Markers indicate the neural-network MAP estimates (NN MAP; lesion ×, WM +). Ellipses indicate the 95% CRs derived from the Gaussian posteriors output by the PS-VAE, i.e. the parameter combinations consistent with the measured signal at 95% confidence. The univariate marginal

probability density functions (PDFs), obtained by projecting each posterior onto the parameter axes, are shown along the top and left of each plot.

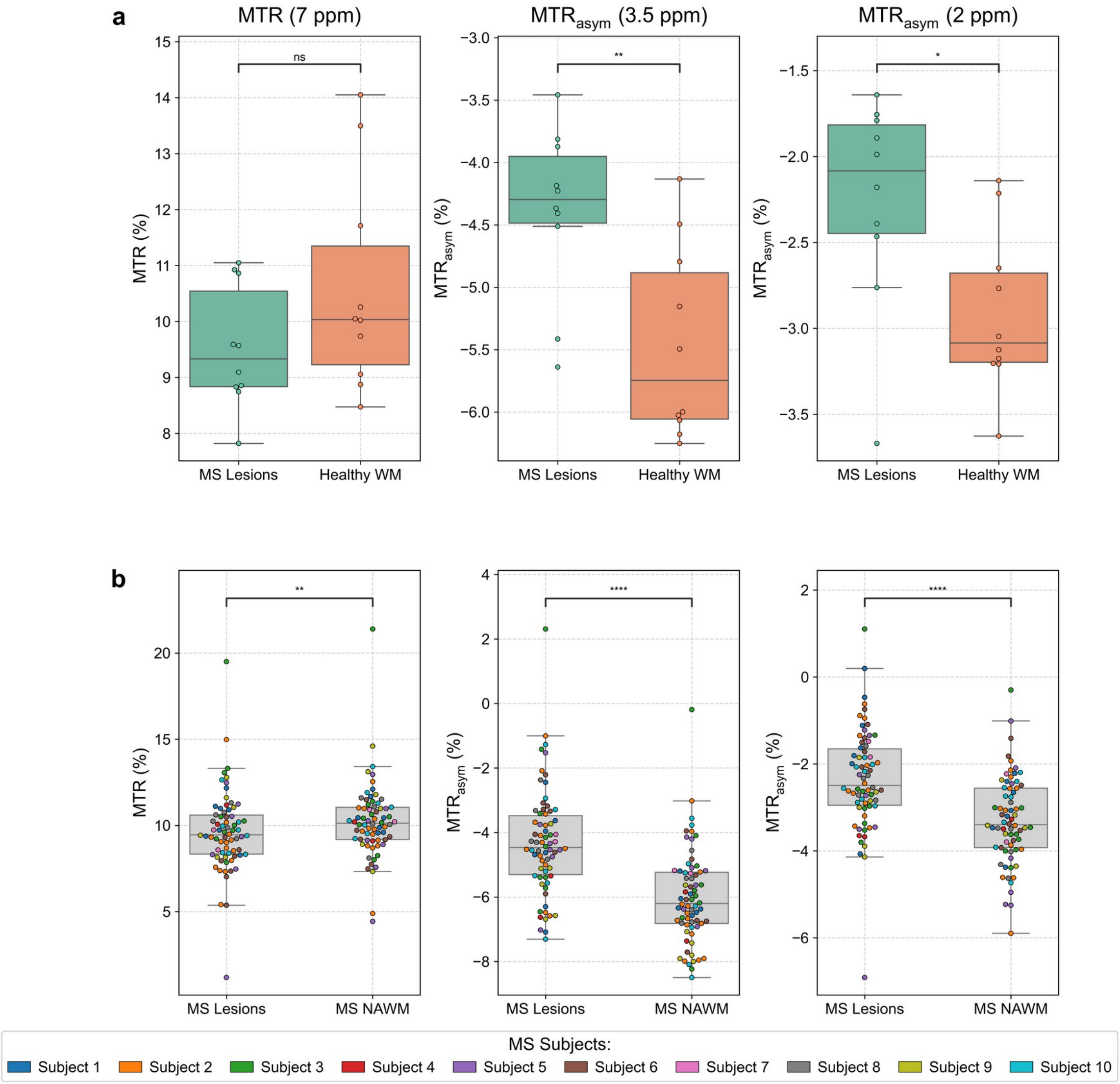

**Fig. 5. Conventional CEST-weighted group comparison analysis. a.** WMLs compared with the WM of healthy volunteers. Each point is the mean over all lesions of one subject with MS (n = 10) or the mean WM value of one healthy volunteer (n = 10). Comparisons used Welch's unpaired two-tailed t-test. **b.** Each WML compared with its contralateral NAWM ROI. Each point is one lesion or its matched NAWM ROI (n = 70 pairs), colored by subject. Comparisons used a paired two-tailed t-test. The metrics are MTR at 7 ppm (semisolid MT), $MTR_{asym}$ at 3.5 ppm (combined amide and rNOE contributions) and $MTR_{asym}$ at 2 ppm (guanidine/creatine-weighted). Boxes indicate the median and interquartile range, and whiskers extend to 1.5× the interquartile range. ns, not significant; *$p \leq 0.05$; **$p \leq 0.01$; ****$p \leq 0.0001$.

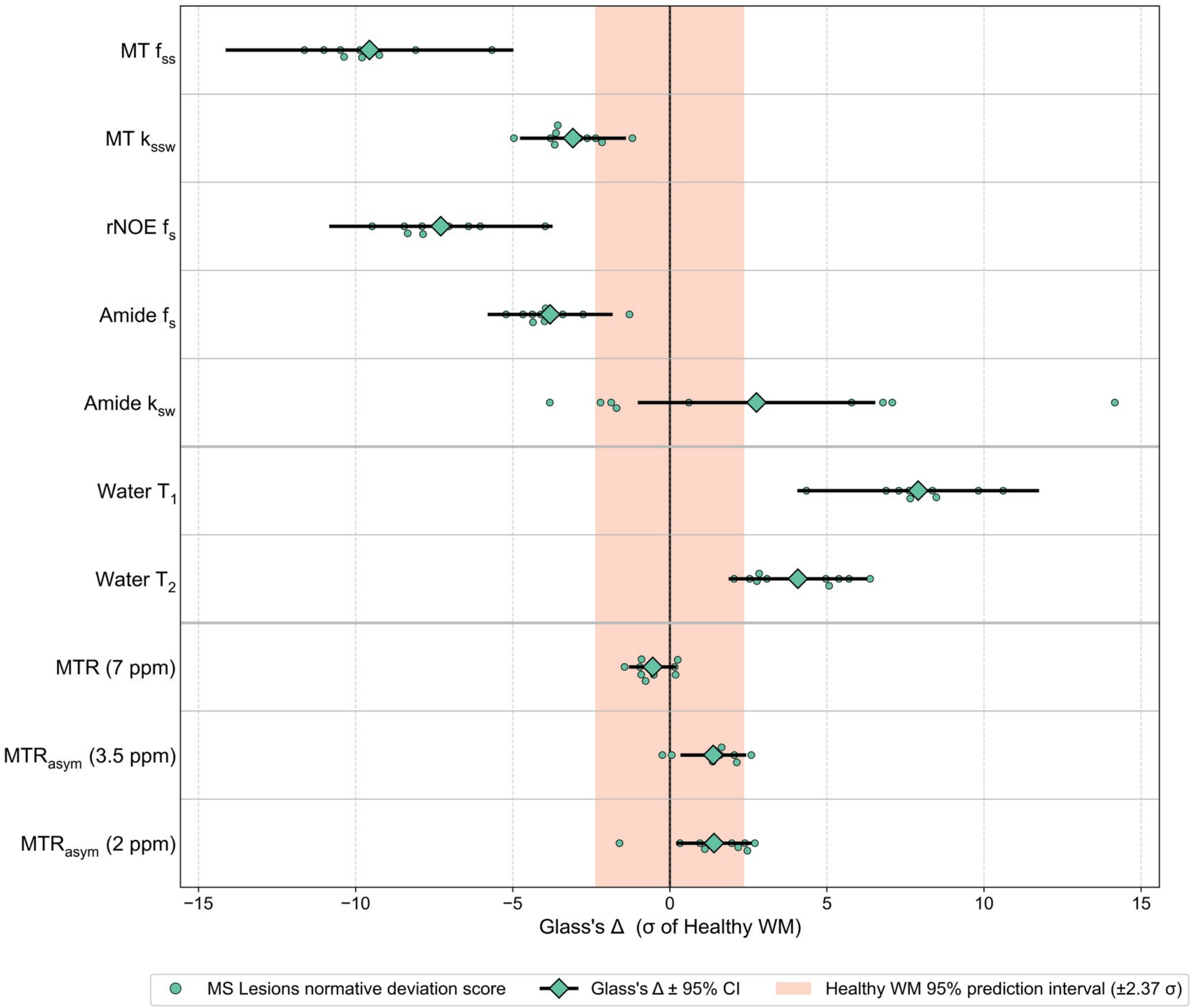

**Fig. 6. Effect sizes of the quantitative and conventional metrics for WMLs relative to healthy WM.** Each point is the normative deviation score of one subject with MS (n = 10): $(\mu_{lesion} - \mu_{HC})/\sigma_{HC}$, where $\mu_{lesion}$ is that subject's mean over all lesion voxels, and $\mu_{HC}$ and $\sigma_{HC}$ are the mean and standard deviation (SD) of the per-subject WM means in healthy volunteers (HC, n = 10). Diamonds indicate the group effect size (mean of the normative deviation scores), Glass's $\Delta = (\mu_{MS} - \mu_{HC})/\sigma_{HC}$, with its analytic 95% CI (horizontal bars). The shaded band is the 95% prediction interval for a new healthy subject ($\pm 2.37\ \sigma_{HC}$). Quantitative metrics are semisolid MT $f_{ss}$ and $k_{ssw}$, rNOE $f_s$, and amide $f_s$ and $k_{sw}$, and water $T_1$ and $T_2$. Conventional metrics are MTR at 7 ppm and $MTR_{asym}$ at 3.5 and 2 ppm. Negative values indicate lower values in WMLs than in healthy WM.

# Supplementary Information

| Parameter | Value |
| --- | --- |
| Saturation pulse power $B_1$ (μT) | [2 2 1.7 1.5 1.2 1.2 3 0.5 3 1 2.2 3.2 1.5 0.7 1.5 2.2 2.5 1.2 3 0.2 1.5 2.5 0.7 4 3.2 3.5 1.5 2.7 0.7 0.5] |
| Saturation pulse frequency offset Ω (ppm) | MT: [8 6 6 10 10 10 8 6 8 14 14 10 6 10 8 6 8 10 14 14 6 8 14 6 14 14 14 8 10 8]<br><br>Amide: 3.5 (for all images)<br><br>rNOE: -3.5 (for all images) |
| Recovery time | 1 s |
| Saturation Train | 31 x 100ms (50% duty cycle) |

**Supplementary Table 1**. **Acquisition parameters used in the CEST MRF protocols.**

| **Scan** | **Time (min:s)** |
| --- | --- |
| Traditional CEST Z-spectrum | 6:18 |
| $T_1$ Map | 1:47 |
| Water $T_2$ | 2:24 |
| $T_2$ Map | 4:12 – 5:58 |
| WASABI | 3:10 |
| Semisolid MT | 5:25 (all 31 images) / 4:17 (first 24 images) |
| rNOE | 5:25 (all 31 images) / 4:17 (first 24 images) |
| Amide | 5:25 (all 31 images) / 4:17 (first 24 images) |
| MP2RAGE | 12:38 |
| FLAIR | 6:47 |

**Supplementary Table 2**. **MRI acquisition times.**

| **Solute** | **Parameter** | **Value** |
| --- | --- | --- |
| Semisolid MT | $T_2$ | 0.04 ms* |
| | $f_{ss}$ range | 0 - 30.0 % |
| | $k_{ssw}$ range | 0 - 50 s $^{1}$ |
| rNOE | $T_2$ | 5 ms |
| | $f_s$ range | 0 - 3.0 % |
| | $k_{sw}$ range | 0 - 20 s $^{1}$ |
| Amide | $T_2$ | 1 ms |
| | $f_s$ range | 0 - 1.0 % |
| | $k_{sw}$ range | 0 - 400 s $^{1}$ |

**Supplementary Table 3**. **Detailed tissue parameters configuration for each ST target as provided to the PS-VAE model.** *A Lorentzian line-shape was used to simulate the semisolid MT.

| | **Healthy Volunteers** | | **Subjects with MS** | |
| --- | --- | --- | --- | --- |
| **Parameter** | WM | GM | NAWM | GM |
| Water $T_1$ (ms) | 1564 ± 56 | 2160 ± 59 | 1567 ± 39 | 2102 ± 52 |
| Water $T_2$ (ms) | 42.9 ± 5.8 | 63.1 ± 9.4 | 44.3 ± 5.4 | 65.7 ± 11.9 |
| Semisolid MT $f_{ss}$ (%) | 15.6 ± 0.6 | 8.6 ± 1.0 | 15.5 ± 1.0 | 8.8 ± 0.6 |
| Semisolid MT $k_{ssw}$ ($s^{\ 1}$) | 18.0 ± 1.3 | 13.7 ± 0.6 | 17.3 ± 0.7 | 13.0 ± 0.7 |
| rNOE $f_s$ (%) | 2.00 ± 0.10 | 1.10 ± 0.09 | 1.96 ± 0.11 | 1.12 ± 0.07 |
| rNOE $k_{sw}$ ($s^{\ 1}$) | 19.92 ± 0.03 | 19.58 ± 0.45 | 19.90 ± 0.05 | 19.54 ± 0.42 |
| Amide $f_s$ (%) | 0.45 ± 0.04 | 0.28 ± 0.03 | 0.43 ± 0.03 | 0.29 ± 0.03 |
| Amide $k_{sw}$ ($s^{\ 1}$) | 109 ± 8 | 113 ± 10 | 110 ± 9 | 113 ± 16 |

**Supplementary Table 4. Quantitative imaging parameters, described as mean ± SD across subjects (n = 10 per group)**. WM = white matter. GM = gray matter. NAWM = normal appearing white matter.

| Image biomarker | Glass's Δ | 95% CI |
| --- | --- | --- |
| MT $f_{ss}$ | -9.56 | [-14.14, -4.98] |
| Water $T_1$ | +7.90 | [+4.06, +11.75] |
| rNOE $f_s$ | -7.29 | [-10.84, -3.73] |
| Water $T_2$ | +4.08 | [+1.87, +6.29] |
| Amide $f_s$ | -3.81 | [-5.80, -1.82] |
| MT $k_{ssw}$ | -3.08 | [-4.77, -1.40] |
| Amide $k_{sw}$ | +2.76 | [-1.02, +6.54] |
| $MTR_{asym}$ at 2 ppm | +1.41 | [+0.20, +2.62] |
| $MTR_{asym}$ at 3.5 ppm | +1.39 | [+0.34, +2.43] |
| MTR at 7 ppm | -0.54 | [-1.30, +0.21] |

**Supplementary Table 5. Effect sizes of the quantitative and conventional metrics for WMLs relative to healthy WM, ranked by magnitude (top to bottom).** Glass's $\Delta = (\mu_{MS} - \mu_{HC})/ \sigma_{HC}$, where $\mu_{MS}$ is the group mean of the per-subject mean lesion values (each over all of that subject's lesion voxels) ($n = 10$ subjects with MS), and $\mu_{HC}$ and $\sigma_{HC}$ are the mean and SD of the per-subject WM means in healthy volunteers (HC, $n = 10$). Negative values indicate lower values in WMLs than in healthy WM. 95% CI, analytic (delta-method) 95% confidence interval of $\Delta$. Metrics are ranked by $|\Delta|$.

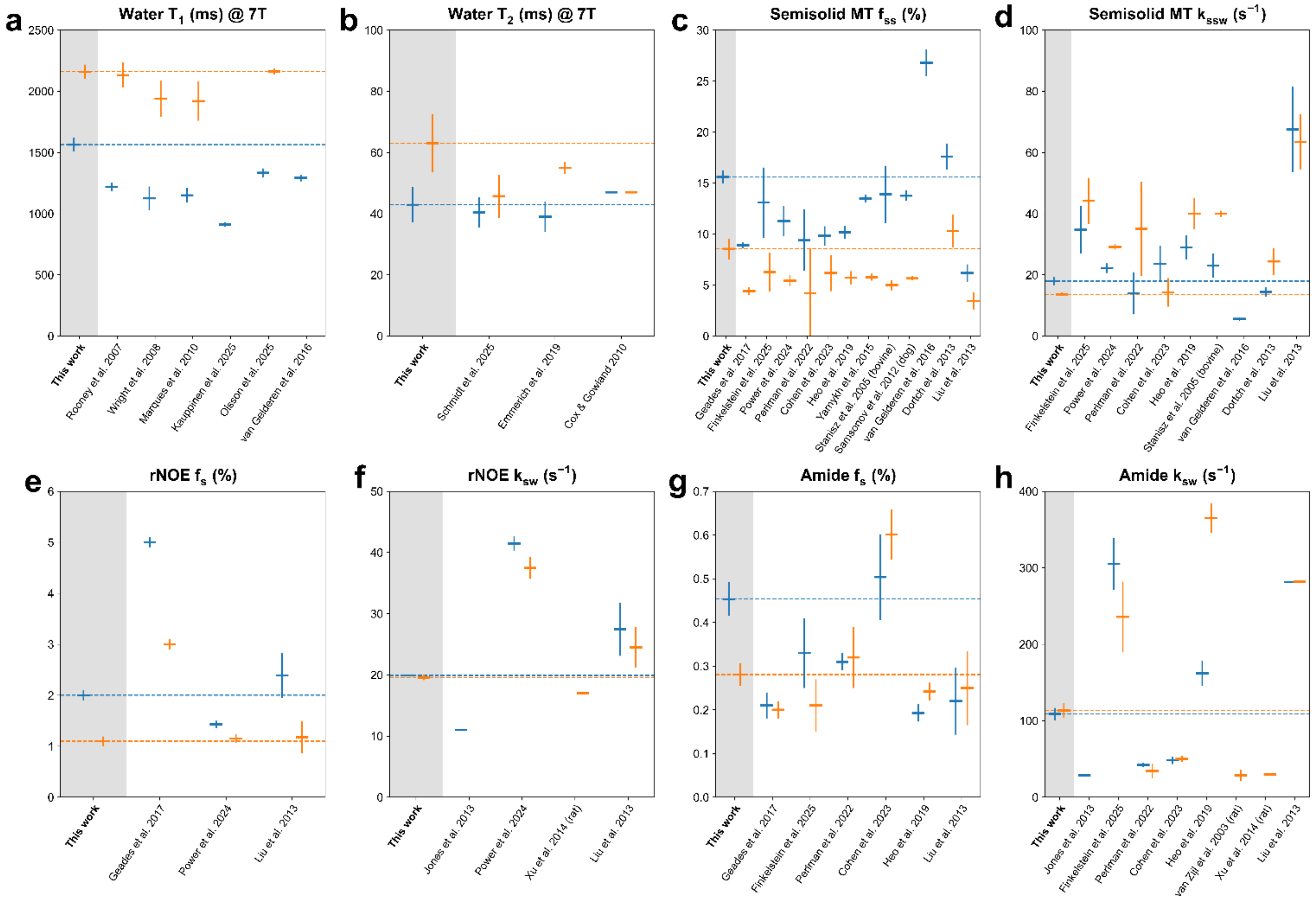

**Supplementary Fig. 1. Quantitative parameters of healthy white and gray matter compared with literature values.** Each panel compares the healthy-volunteer values reported here (first column, shaded; n = 10, 7T, CEST-MRF with PS-VAE) with previously reported values. For each study, the horizontal tick is the reported mean and the vertical bar ±1 SD (if reported) for white matter (WM, blue) and gray matter (GM, orange); dashed lines extend the means reported here across the panel to facilitate easy comparison. Data are from human subjects unless a species is given in parentheses. (**a**) Water $T_1$ (supplementary refs[1,2,3,4,5,6]) and (**b**) water $T_2$ (supplementary refs[7,8,9]), 7T studies only. (**c**) Semisolid MT proton volume fraction $f_{ss}$ (supplementary refs[6,10,11,12,13,14,15,16,17,18,19,20]) and (**d**) exchange rate $k_{ssw}$ (supplementary refs[6,10,12,13,14,15,17,19,20]). (**e**) rNOE proton volume fraction fs (supplementary refs[11,13,20]) and (**f**) exchange rate $k_{sw}$ (supplementary refs[13,20,21,22]). (**g**) Amide proton volume fraction $f_s$ (supplementary refs[10,11,12,14,15,20]) and (**h**) exchange rate $k_{sw}$ (supplementary refs[10,12,14,15,20,21,22,23]).

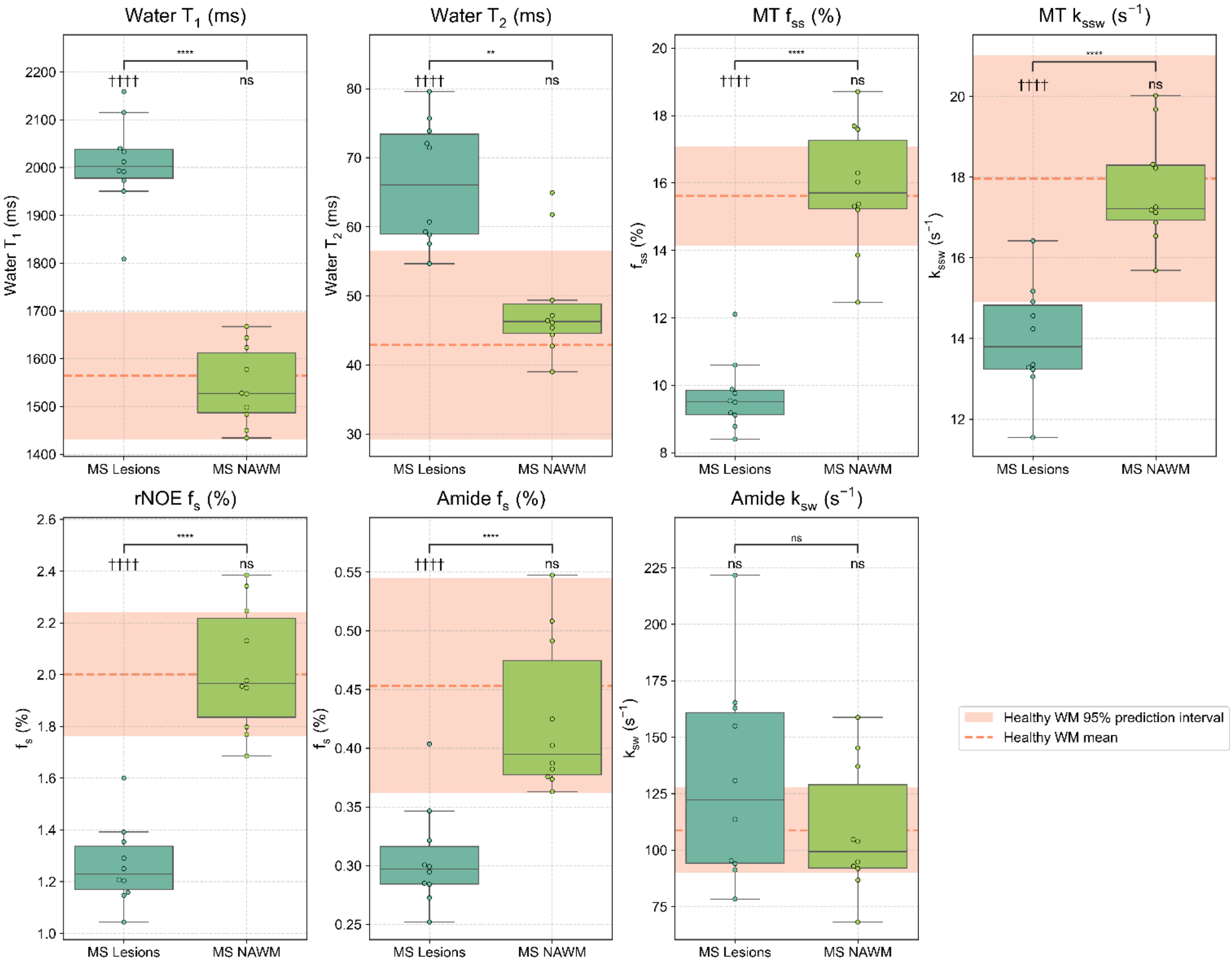

**Supplementary Fig. 2. Subject-level comparison of lesions, NAWM and healthy WM.** Per-subject mean values of each quantitative parameter in WMLs (pooled over all lesions) and in the matched contralateral NAWM (n = 10 subjects with MS). Brackets indicate paired two-tailed t-tests between lesions and NAWM. Daggers indicate Welch's two-tailed t-tests of each ROI against healthy WM (n = 10 volunteers). The dashed line and shaded band indicate the healthy-WM mean and 95% prediction interval for a single subject not included in the healthy cohort. Boxes indicate the median and interquartile range. ns, not significant; **P ≤ 0.01; ***P ≤ 0.001; ****P ≤ 0.0001; ††††P ≤ 0.0001

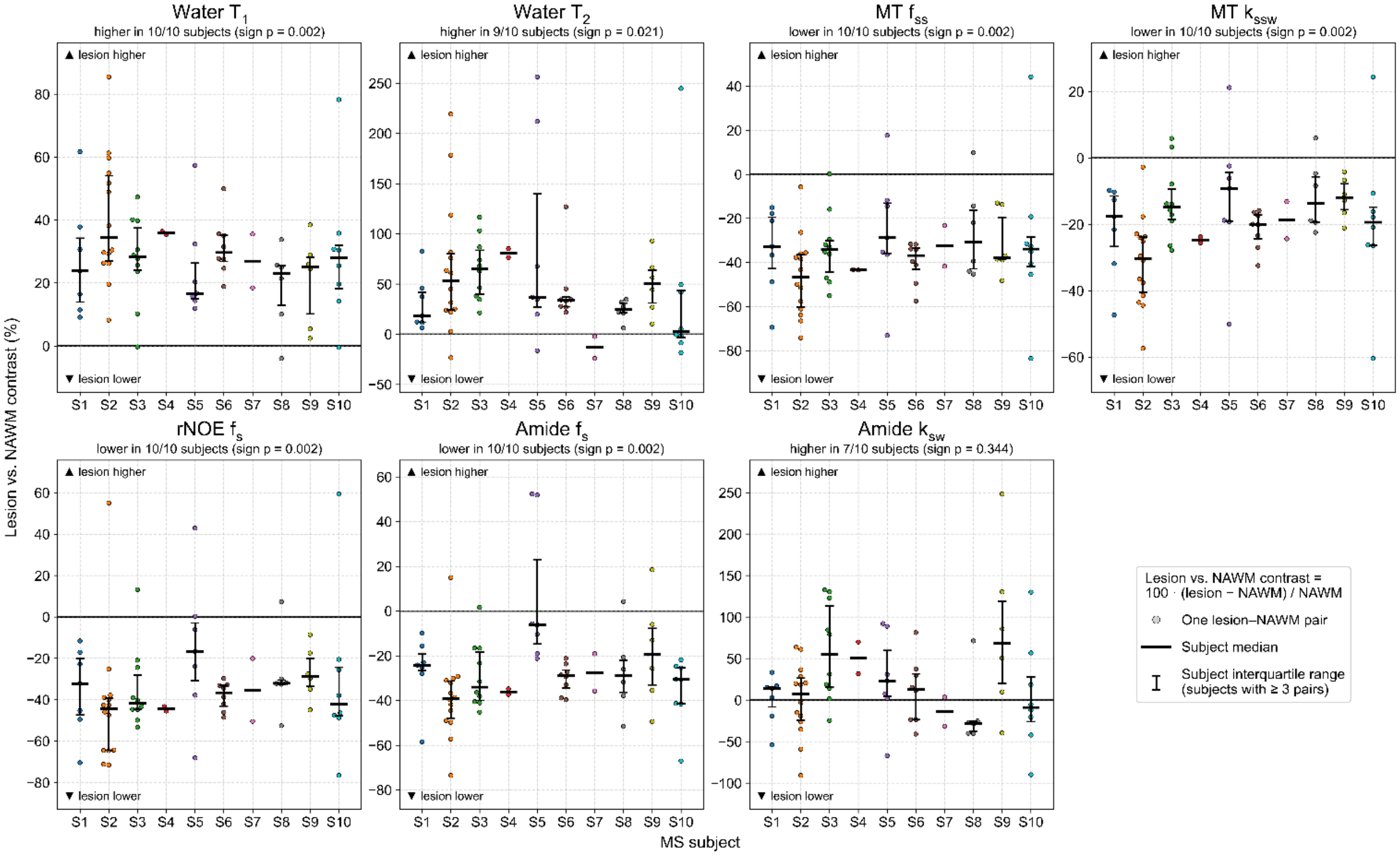

**Supplementary Fig. 3. Lesion-to-NAWM contrast for each lesion and subject with MS.** Each panel depicts one quantitative parameter (water $T_1$ and $T_2$, semisolid MT $f_{ss}$ and $k_{ssw}$, rNOE $f_s$, amide $f_s$ and $k_{sw}$). Each point represents one lesion and the matched contralateral NAWM ROI (70 pairs in total), expressed as the lesion-vs-NAWM contrast, calculated as: $100 \cdot (\text{lesion} - \text{NAWM})/\text{NAWM}$ (%). Points are grouped and colored by subject with MS (S1–S10). Positive or negative values mean that the result in the lesion is higher or lower than in the associated NAWM respectively. Black horizontal bars indicate the per-subject median, and error bars mark the interquartile range. Subjects S4 and S7 had only two lesions each, so no error bar is shown. Above each panel is the number of subjects whose median contrast had the most common sign, together with a two-sided sign test across subjects ($n = 10$). The direction was consistent in all ten subjects for water $T_1$, semisolid MT $f_{ss}$ and $k_{ssw}$, rNOE $f_s$ and amide $f_s$ ($p = 0.002$ each), and in nine of ten subjects for water $T_2$ ($p = 0.021$). Amide $k_{sw}$ was higher in only seven of ten subjects ($p = 0.344$).

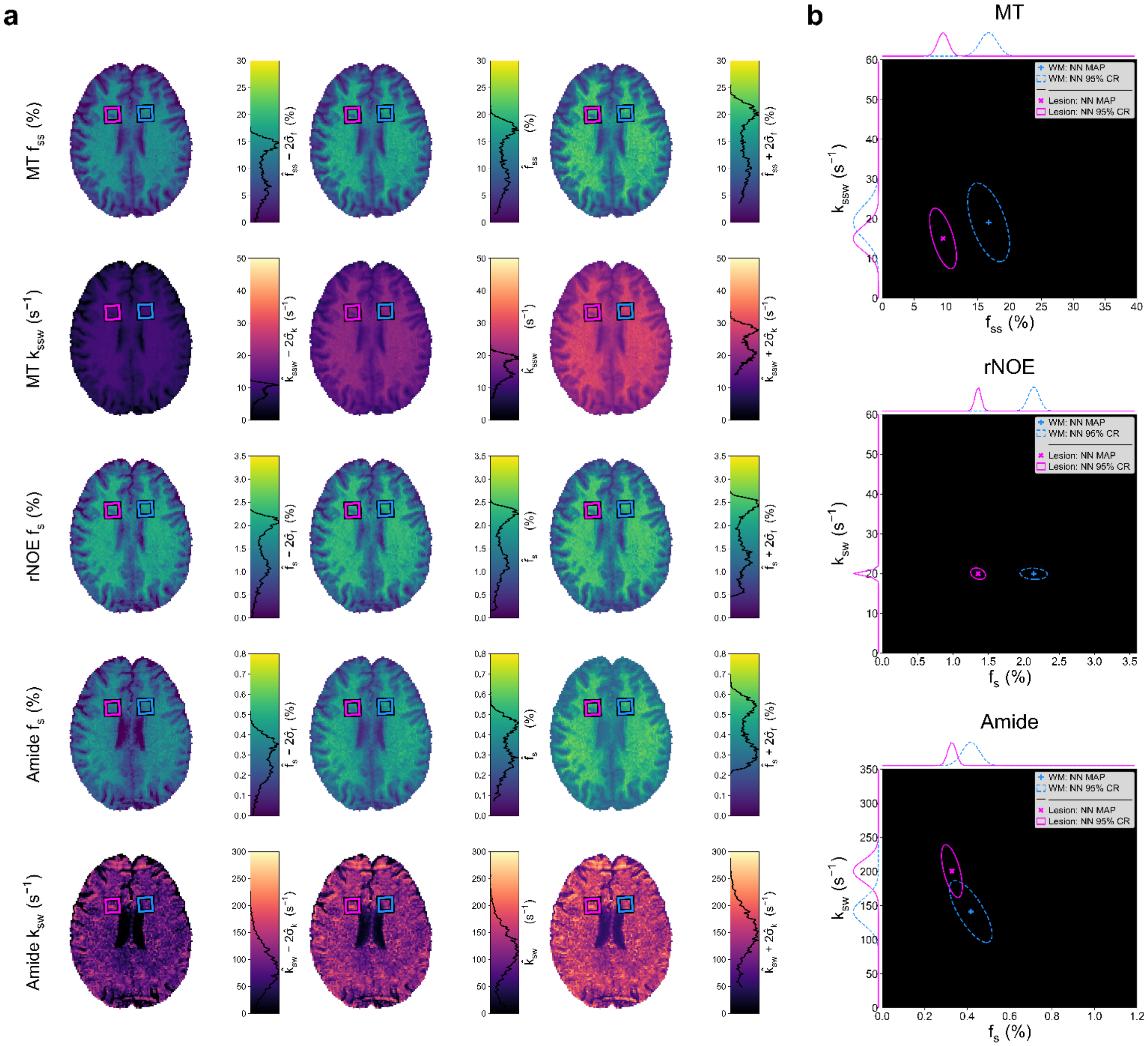

**Supplementary Fig. 4. Uncertainty-aware quantification of the semisolid MT, rNOE and amide tissue parameters in another subject with MS. a,** PS-VAE MAP maps (center) with the lower (MAP − $2\hat{\sigma}$) and upper (MAP + $2\hat{\sigma}$) bounds of the univariate confidence interval. **b**, Multi-parametric 95% confidence regions and marginal PDFs for randomly chosen lesion (magenta) and WM (blue) pixels. The panel layout and visualization conventions follow **Fig. 4.**

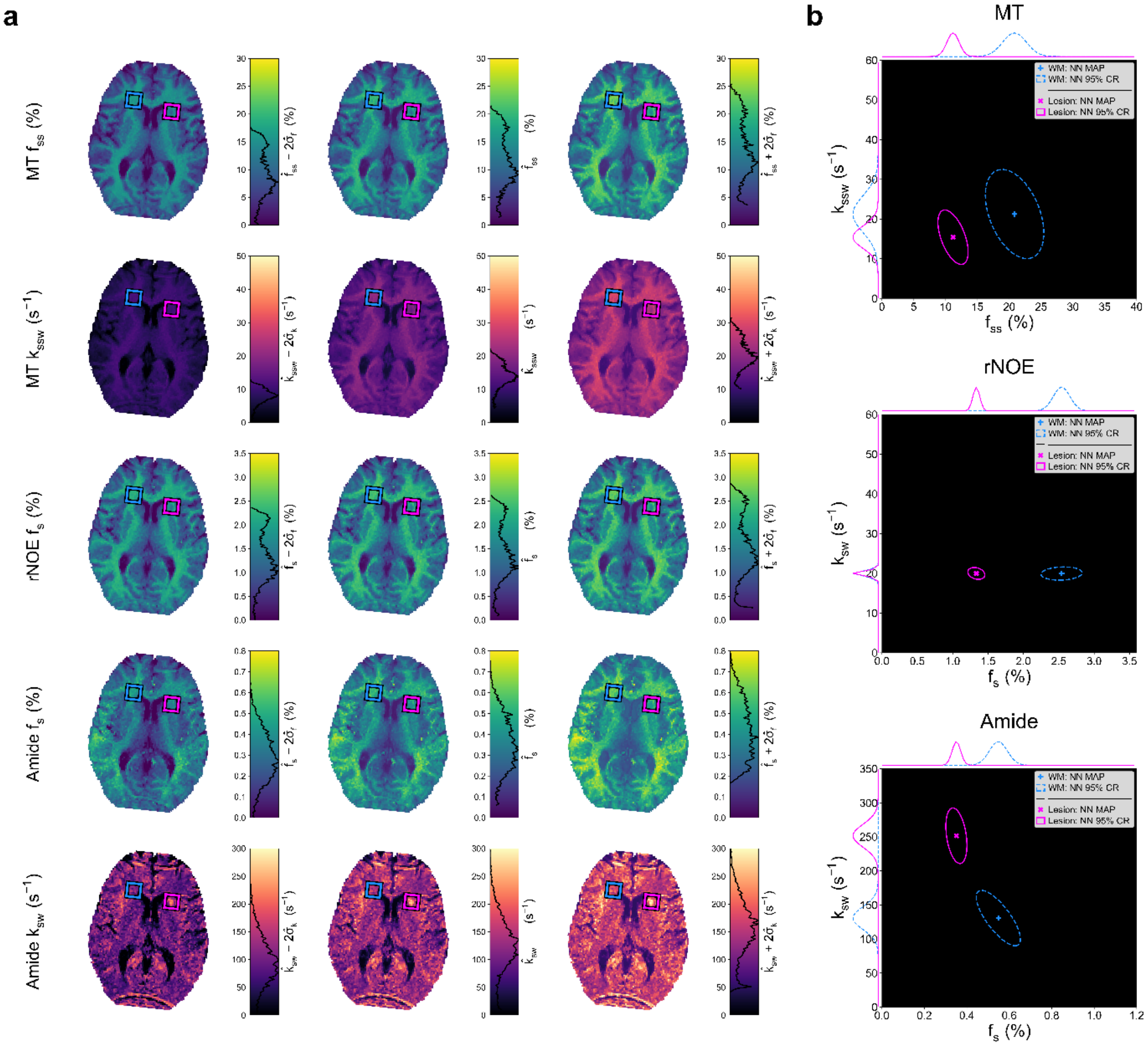

**Supplementary Fig. 5. Uncertainty-aware quantification of the semisolid MT, rNOE and amide tissue parameters in a third subject with MS. a.** PS-VAE MAP maps (center) with the lower (MAP $- 2\hat{\sigma}$) and upper (MAP $+ 2\hat{\sigma}$) bounds of the univariate confidence interval. **b**. Multi-parametric 95% confidence regions and marginal PDFs for randomly chosen lesion (magenta) and WM (blue) pixels. The panel layout and visualization conventions follow **Fig. 4.**

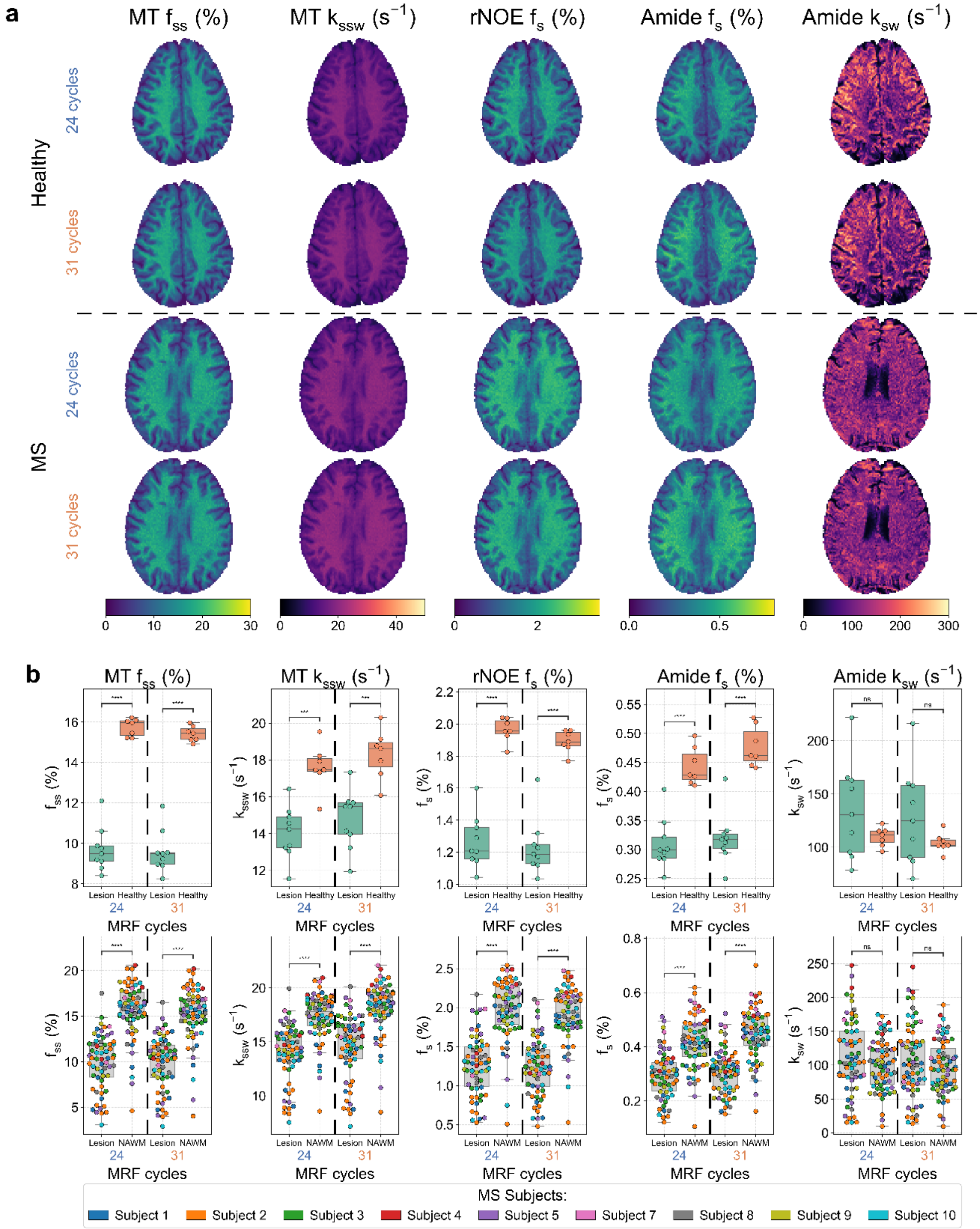

**Supplementary Fig. 6. Comparison of tissue parameters estimated from the first 24 and from all 31 MRF cycles. a.** PS-VAE maps of the semisolid MT proton volume fraction ($f_{ss}$) and exchange rate ($k_{ssw}$), the rNOE proton volume fraction ($f_s$), and the amide proton volume fraction ($f_s$) and exchange rate ($k_{sw}$), in a representative healthy volunteer (**top**) and a representative subject with MS (**bottom**). For each subject, maps were estimated from the first 24 cycles (**upper row**) and from all 31 cycles (**lower row**) of the same acquisition. Each parameter is displayed on a common color scale. **b.** Group comparisons repeated for each sequence length (24 and 31 cycles). **Top.** per-subject mean lesion values vs healthy WM (Welch's two-tailed t-test). **Bottom.** individual lesions vs the contralateral NAWM ROIs (paired two-tailed t-test), colored by subject. Boxes indicate the

median and interquartile range. ns, not significant; $*P \leq 0.05$; $**P \leq 0.01$; $***P \leq 0.001$; $****P \leq 0.0001$.

## Supplementary References